\documentclass[11pt]{article}
\usepackage[journal=jcap,stage=submission,logging=stdout]{jsty3-author}
\usepackage{graphicx}
\usepackage{dcolumn}
\usepackage{bm}
\usepackage{hyperref}
\usepackage{natbib}
\usepackage{mathtools}
\usepackage{physics}
\usepackage{subcaption}
\usepackage{mathrsfs}

\title{Wheeler-DeWitt scattering of the Bianchi I Universe off a transient energy density}

\history{ver}{2026-12-29}

\author{a,b}{Simone Lo Franco}{simone.lofranco@uniroma1.it}{0009-0004-4506-403X}
\author{c,a}{Giovanni Montani}{giovanni.montani@enea.it}{0000-0002-2550-5553}

\affiliation{a}{Department of Physics, Sapienza University of Rome, Piazzale Aldo Moro, 2, 00185 Roma, Italy}
\affiliation{b}{INFN Section of Rome 1, Sapienza University of Rome, Piazzale Aldo Moro, 2, 00185 Roma, Italy}
\affiliation{c}{ENEA, Fusion and Nuclear Safety Department, C.R. Frascati, Via E. Fermi, 45, Frascati, 00044, Roma, Italy}

\abstract{We study the Wheeler-DeWitt dynamics of a Bianchi I Universe in which a transient matter phase produces a symmetric bump in the rescaled energy density, with the isotropic Misner variable as a relational clock. Classically, the bump never reverses the collapse and only delays the Kasner trajectory. In the quantum theory, the bump induces transitions from collapsing to expanding states, which we interpret as a Quantum Big Bounce and compute exactly. The bounce can dominate only at energies below a scale set by the inverse width of the bump, and it is exponentially suppressed above it. For wave packets narrow in momentum, the favored transitions are elastic and follow a Kasner line shifted by the analogue of the Wigner time delay, which reduces to the classical delay at high energies. High-energy wave packets therefore continue their classical, delayed collapse until they spread, whereas the Quantum Big Bounce is a feature of low-energy states, which cannot be regarded as semiclassical.}

\AtBeginDocument{\nolinenumbers}

\begin{document}

\section{Introduction}

The most important implication of the Loop Quantum Gravity (LQG) framework
\cite{Thiemann:2007pyv} in the cosmological sector has been the emergence of a bouncing cosmology, in which the singularity is removed and the Universe exhibits a minimum (non-zero) volume \cite{Ashtekar:2006rx,Ashtekar:2006wn,Ashtekar:2011ni}. Although a series of critical analyses have been developed on the so-called ``Loop Quantum Cosmology'' (LQC), see \cite{Cianfrani:2010ji,Cianfrani:2011wg,Bojowald:2020wuc}, this bouncing scenario constitutes a significant regularization of the ultraviolet divergence of the primordial Universe, and offers an intriguing paradigm for a new interpretation of the Universe origin and history \cite{Brandenberger_2013,Alexander:2015pda,Brandenberger:2016vhg,Montani:2018uay,Giesel:2026fsp}. For a possible, more rigorous link between the Loop Quantum Gravity formulation, based on the $SU(2)$ symmetry, and the Ashtekar School construction, see \cite{Bojowald:2012we,Cianfrani:2012gv,Bruno:2023aco,Bruno:2023all,Bruno:2024vxx,Bruno:2026aaz}. \\

Although the bouncing cosmology has to be regarded as a full quantum feature, because the Universe volume has a discrete spectrum, bounded from below by a finite non-zero value \cite{Rovelli:1994ge,Bojowald:2003md,Ashtekar:2003hd}, nonetheless its emergence has been discussed on a semiclassical level, when Loop Quantum Cosmology acquires an effective character, overlapping the cosmological implementation of the so-called ``Polymer Quantum Mechanics'' (PQM) \cite{Corichi:2006qf,Corichi:2007tf}, e.g., see the works \cite{MartinBenito2008,Ashtekar:2009vc,Lecian:2013rea,Ashtekar:2015iza,Moriconi:2017bvs,Montani:2018bxv,Giovannetti:2020nte,Barca:2021qdn,Giovannetti:2021bqh,Ashtekar:2026hbk}; see also the analyses in Spinfoam Cosmology \cite{Bianchi:2010zs,Rovelli:2013osa,Han:2024ydv} and in modified $f(R)$-gravity in \cite{DeAngelis:2021afq,DeAngelis:2022qhm,Limongi:2025jsh}. \\

It is worth noting that in \cite{Wald:1993kj} the possibility of constructing a suitable Hilbert space for the Bianchi homogeneous universes has been investigated, based on the pseudo-Riemannian character of the minisuperspace metric. In \cite{Giovannetti:2022qje} and in \cite{LoFranco:2024nss} (see also \cite{Giovannetti:2023psb}), this perspective, considering that the minisuperspace has a reliable pseudo-Riemannian structure, has been pushed forward by considering the possibility of a Relativistic Quantum Mechanics formulation of the Wheeler-DeWitt (WDW) equation \cite{DeWitt:1967ub,DeWitt:1967uc,DeWitt:1967yk}, which takes the morphology of a Klein-Gordon equation \cite{Mostafazadeh2004}. In particular, this picture made it possible to construct a non-zero transition amplitude for the emergence of a quantum bounce, viewed as a scattering process in which the positive frequency solutions (associated with the collapsing Universe) are interchanged into negative ones (corresponding to an expanding Universe). The main merit of these analyses has been in outlining how the Wheeler-DeWitt equation cannot simply be regarded as describing a singular cosmology. In fact, as soon as we consider anisotropic Universes, like the Bianchi ones, the wave packets localized in space unavoidably spread toward the singularity and no notion of classical trajectory survives \cite{Giovannetti:2022qje}. Furthermore, positive and negative frequency solutions can always co-exist, and a superposition of these two states contains both the expansion and contraction features of the Universe.\\

A crucial role in constructing this new scattering paradigm for a quantum Big Bounce has been played by the possibility of dealing with an ekpyrotic term dominating the very early Universe dynamics, see the analysis in \cite{lofranco:2026}, where the scalar field is adopted as a physical clock instead of the Universe volume (for a complete characterization of the scattering picture, see the study in \cite{LoFranco:2025myd}, where the Mixmaster model \cite{Misner_mixmaster68,misner_qc1} is represented via a transition amplitude between states from the same frequency sector). \\

In this paper, we implement the scattering paradigm in the minisuperspace by considering the energy density associated with a self-interacting scalar field, whose potential has the structure of a local negative minimum followed by a positive maximum: the resulting contribution is a transient bump in the Universe ``matter'' energy density, and its effect on the quantum dynamics is investigated in some detail. It is worth remarking that here, as in \cite{Giovannetti:2022qje}, the time-like variable is identified with the Universe volume, i.e.\ with the Misner isotropic variable. This is possible because our dynamics lives in a single branch of the time variable range, while there the expanding and collapsing solutions exist, so that the monotonic character of the time variable, on a classical level, is never affected.\\

In more detail, we characterize a transient effective energy density in terms of the equation of state parameter of a perfect relativistic fluid, and we investigate the conditions under which such a density is generated by a self-interacting inflaton field. Then, from the classical equations of motion, we reconstruct the specific profile of the scalar field self-interaction potential that induces a symmetric bump in the effective energy density. The Hamiltonian constraint, in the presence of the effective energy density, is quantized in a Wheeler-DeWitt fashion, and the induced transition amplitudes between quantum Kasner solutions are computed. Quantizing an energy density that results from the classical equations of motion can be considered representative of states whose scalar field mean-value evolution follows the classical trajectory, at least over some reasonable relational time interval, and can be thought of as the result of an averaging over such states. The solutions of the complete WDW equation are available, and the non-perturbative transition amplitudes of a single-frequency incident collapsing state are distinguished in terms of {\it bouncing} and {\it collapsing transitions}. As the Universe must be localized in both Misner variables and their conjugate momenta, we introduce an overcomplete set of Gaussian states. We then discuss their time-conditioned evolution in a KG-like theory, and we provide a distinction between semiclassical and quantum states. Eventually, the transition amplitudes of these localized states are computed, and we investigate which transitions are favored depending on which kind of state is incident. \\

The paper is structured as follows: In Sec. \ref{sec:PFBI}, we discuss the features of a perfect relativistic fluid in a Bianchi I Universe. In Sec. \ref{sec:eedsisf}, we show how to reconstruct the self-interaction potential of a massless scalar field yielding a dynamical energy density, being symmetric and transient. In Sec. \ref{sec:BIWDW}, we discuss the WDW quantization of this model, and we present the solutions of the associated equation. Following Relativistic Quantum Mechanics prescriptions, in Sec. \ref{sec:rqtaim}, we compute the transition amplitudes between independent solutions that are induced by the effective energy density. In Sec. \ref{sec:BIUls}, we discuss the features of a Gaussian overcomplete set of wave packets, while in Sec. \ref{sec:tals}, we compute the associated transition amplitudes. To conclude, the results of the present work are discussed in Sec. \ref{sec:concl}.  

\section{\label{sec:PFBI}Perfect fluid in a Bianchi I Universe}
\begin{figure}
    \centering
    \includegraphics[width=0.6\linewidth]{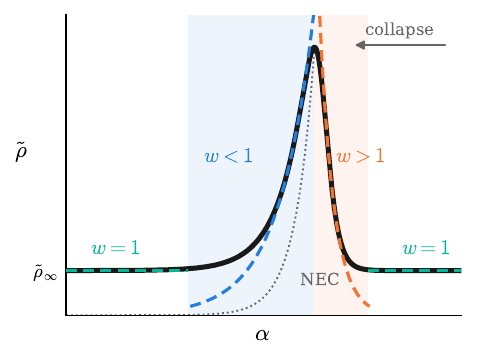}
    \caption{A transient rescaled effective energy density $\tilde\rho$, generated along a collapsing trajectory, compared with its approximation in terms of perfect fluids' effective densities. The grey dotted line represents the most rapid decrease allowed by the NEC, i.e., $w=-1$.}
    \label{fig:1}
\end{figure}

Let us consider a Bianchi I model filled with a minimally coupled perfect fluid of energy density $\rho$ and pressure $\mathrm{p}$, and equation of state $\mathrm p =w\rho$. In Misner's coordinates $\{\alpha,\beta_\pm\}$, the Hamiltonian constraint of the model reads as
\begin{equation}
    \mathcal{H}=\frac{v_0}{\lambda} e^{-3\alpha}(-p_\alpha^2 +p_-^2+p_+^2 + \lambda e^{6\alpha}\rho)\approx 0\,,
    \label{eq-II:ham-constr}%
\end{equation}
where $v_0$ is the fiducial volume, $\lambda=12v_0^2/\mathcal{K}$, $\mathcal{K}$ is the usual Einstein constant, and $\{p_\alpha,p_\pm\}$ are the conjugate momenta. The continuity equation of a perfect fluid written in terms of the isotropic variable $\alpha$ is
\begin{equation}
    \partial_\alpha \rho =-3(\rho + \mathrm{p})=-3(1+w)\rho\,.
\end{equation}
Notice that the equation above holds at the dynamical level. Here we want to study that class of energy densities whose contribution to the Hamiltonian constraint is a transient positive profile between two equal asymptotic values. This particular form admits a straightforward relativistic quantum scattering description. To this end, let us define the rescaled energy density and pressure, respectively, $\tilde{\rho}\equiv\lambda e^{6\alpha} \rho\,,\ \tilde{\mathrm{p}}\equiv \lambda e^{6\alpha} \mathrm{p}$. If we want $\tilde{\rho}\to \tilde{\rho}_\infty\equiv \text{const}$ for $|\alpha| \to \infty$, our system must approach the $w=1$ solution asymptotically, i.e., that of a massless free scalar field. A transient positive bump requires a phase in which the energy density increases to a maximum, followed by one in which it decreases toward its asymptotic value. Along a collapsing trajectory, the first regime requires an ultra-stiff fluid ($w>1$), violating the Dominant Energy Condition $\mathrm{p}\leq \rho$, while the second requires $w<1$ in general. The Null Energy Condition $\rho + \mathrm{p} \geq 0$ bounds the admissible EOS parameters that do not yield phantom behavior \cite{Caldwell:1999ew,Nojiri:2013ru,Battefeld:2014uga}. In particular, it requires that $w \geq -1$. It is important to notice that this condition implicitly bounds the steepness of the $\tilde \rho$ decrease. In fact, by integrating the NEC with respect to $\alpha$, we find that a decrease in the rescaled energy density $\tilde \rho_2 \to \tilde \rho_1<\tilde \rho_2$, when moving from $\alpha_2 \to \alpha_1<\alpha_2$, requires 
\begin{equation}
    \Delta\alpha \geq \frac{1}{6} \log{\frac{\tilde \rho_2}{\tilde \rho_1}}\,,
\end{equation}
where $\Delta\alpha \equiv \alpha_2 - \alpha_1$. Therefore, the rescaled energy density cannot drop faster than $\exp{-6\Delta\alpha}$ towards the initial singularity, without a phantom phase. On the other hand, the NEC does not add any constraint on energy density increases, and they can occur in an arbitrarily small interval $\Delta\alpha$. We can therefore outline the features of the matter content that can generate a transient energy density profile with respect to $\alpha$, as summarized in Fig. \ref{fig:1}. At the classical level, such an interaction can never induce a turning point, and the evolution with respect to $\alpha$ is always monotonic. In fact, since the constraint in Eq. (\ref{eq-II:ham-constr}) is cyclic in $\beta_\pm$, $p_\pm$ are conserved quantities, while the specific $\tilde\rho(\alpha)$ ensures that $p_\alpha$ is conserved asymptotically, i.e., $p_\alpha \to p_{\alpha,\infty} =const$ for $|\alpha| \to \infty$. In those regions, the Universe follows the classical Kasner trajectories:
\begin{equation}
    \beta^{\kappa}_\pm(\alpha)=\beta_{\pm,0} - v_\pm(\alpha -\alpha_0)\,,
\end{equation}
where $\beta_{\pm,0},\alpha_0$ are initial conditions, and $v_\pm \equiv p_\pm/p_{\alpha,\infty}$ are the components of the anisotropy velocity. Therefore, the only appreciable effect induced by this energy density on the Universe's dynamics is an $\alpha$-delay between the initial and final Kasner trajectories. Notice also that no classical Big Bounce can occur in this setting, since we can infer that $p_\alpha^2 >0\,,\ \forall \alpha$ from Eq. (\ref{eq-II:ham-constr}). Given the present discussion, a massless scalar field is a good candidate for reproducing such an effective energy density, and we investigate which self-interaction potential is required. 

\section{\label{sec:eedsisf}Effective energy density of a self-interacting scalar field}
\begin{figure}
    \centering
    \includegraphics[width=0.6\linewidth]{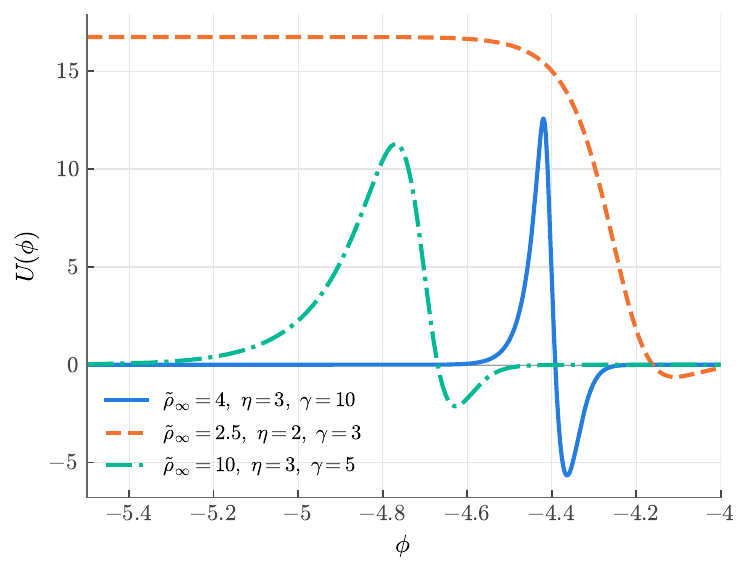}
    \caption{Plot of the reconstructed scalar field self-interaction potential inducing the density in Eq. (\ref{eq-III:rho_sech}) for different choices of $\tilde{\rho}_\infty,\eta,\gamma$.}
    \label{fig:2}
\end{figure}

Let us consider a Bianchi I model filled with a homogeneous massless scalar field $\phi$ and a self-interaction potential $U(\phi)$. We consider this scalar field to induce the following effective energy density dynamically:
\begin{equation}
    \tilde\rho_\phi(\alpha) = \tilde{\rho}_\infty +\eta\, \text{sech}^2(\gamma\alpha)\,,
    \label{eq-III:rho_sech}%
\end{equation}
with $\tilde{\rho}_\infty,\gamma,\eta>0$. This choice of $\tilde\rho_\phi(\alpha)$ represents a symmetric bump of height $\eta$ centered around $\alpha=0$ and width proportional to $1/\gamma$. Asymptotically, it approaches the value $\tilde{\rho}_\infty$ when $|\alpha|$ is large. As anticipated, this kind of effective energy density induces a delay $\tau^{cl}$ between the initial and final Kasner trajectories, as found by solving Hamilton's equations of motion. In fact, considering a collapsing Universe, the relational trajectory of anisotropies reads as (see App. \ref{app:classical})
\begin{equation}
    \beta_\pm (\alpha) = \beta_{\pm}(0) - \frac{v_\pm}{\gamma} \sinh^{-1}\left[ \frac{\sinh(\gamma\alpha)}{\sqrt{1+\eta/p^2_{\alpha,\infty}}}\right].
\end{equation}
Hence, $\beta_\pm(\alpha) \xrightarrow[\alpha \to +\infty]{} \beta^\kappa_\pm (\alpha)$, and $\beta_\pm(\alpha) \xrightarrow[\alpha \to -\infty]{} \beta^\kappa_\pm (\alpha-\tau^{cl})$, where the delay reads as 
\begin{equation}
    \tau^{cl}=-\frac{1}{\gamma}\log{\left(1+\frac{\eta}{p^2_{\alpha,\infty}}\right)}\,.
    \label{eq-III:tau_cl}%
\end{equation}
Here, $p^2_{\alpha,\infty}\equiv p_+^2+p_-^2 + \tilde{\rho}_\infty$. Notice that for either fast transient densities ($\gamma \gg 1$) or when the asymptotic energy dominates the density bump magnitude ($p^2_{\alpha,\infty} \gg \eta$), the delay tends to be small. After solving the equations of motion of such a system, one can characterize the massless scalar field inducing the specific $\tilde\rho_\phi(\alpha)$ in Eq. (\ref{eq-III:rho_sech}). For such a matter content, the energy density appearing in Eq. (\ref{eq-II:ham-constr}) reads as (see App. \ref{app:classical})
\begin{equation}
    \rho_\phi =\frac{e^{-6\alpha}}{2v_0^2}p_\phi^2+U(\phi)\,,
\end{equation}
where $p_\phi$ is the momentum conjugate to the scalar field. Considering a collapsing Universe and a backward-propagating $\phi$, the reconstruction of $U(\phi)$ can be made by solving the following set of equations (see App. \ref{app:classical}):
\begin{subequations}
    \begin{equation}
        U(\alpha)=\frac{e^{-6\alpha}}{6\lambda}\partial_\alpha \tilde{\rho}_\phi(\alpha)\,,
        \label{eq-III:reconstruction-I}%
    \end{equation}
    \begin{equation}
        \partial_\phi \alpha = \sqrt{\frac{\mathcal{K}(\tilde{\rho}_\phi+k^2)}{6\tilde{\rho}_\phi-\partial_\alpha \tilde{\rho}_\phi}}\,,
        \label{eq-III:reconstruction-II}%
    \end{equation}
    \label{eq-III:reconstruction}%
\end{subequations}
where $k^2 \equiv p_+^2 + p_-^2=\text{const}$ (the Hamiltonian constraint is independent of $\beta_\pm$). The equations above are valid when $\partial_\alpha\rho_\phi\leq0$, the previously discussed NEC, and $\tilde{\rho}(\alpha) \geq -k^2$. Here, violating the NEC would lead to ghost behavior in the scalar field \cite{Rubakov:2014jja}, i.e., $p_\phi^2 < 0$. In light of Eq. (\ref{eq-III:reconstruction-I}), the scalar field potential that would induce such a density is bounded when $\gamma \geq 3 \equiv \gamma_{\min} $. As previously discussed, the NEC bounds how fast the energy density can decrease along a collapsing trajectory. For the density in Eq. (\ref{eq-III:rho_sech}), this condition translates to an upper bound on $\gamma$, confining the parameter space region that admits a construction from a scalar field without a phantom character. To be more precise, let us define the ratio $\mathrm{r} \equiv \tilde{\rho}_\infty/\eta$ and the variable $\mathrm{s} \equiv \text{sech}^2(\gamma\alpha) \in(0,1]$. The NEC condition $6\tilde{\rho}_\phi-\partial_\alpha \tilde{\rho}_\phi \geq0$ reads as
\begin{equation}
    \gamma \leq \frac{3(\mathrm{r+s})}{\mathrm{s\sqrt{1-s}}}\,,
\end{equation}
where we assumed that $\alpha<0$ (it is easy to check that the NEC is always satisfied for $\alpha>0$). Minimizing with respect to $\mathrm{s}$, we find the maximum possible value of $\gamma$, i.e.,
\begin{equation}
    \gamma_{{\max}} = \frac{3(\mathrm{r+s_{min}})}{\mathrm{s_{min}\sqrt{1-s_{min}}}}\,,
\end{equation}
where $\mathrm{s_{min}=\frac{1}{2}(-3r +\sqrt{9r^2+8r})}$ (see App. \ref{app:classical}). It is interesting to study the following asymptotic behaviors. For $\mathrm{r} \to \infty $ we have $\gamma_{\max} \approx \frac{3\sqrt{3}}{2}(3 \mathrm{r}+2)$. Therefore, if the asymptotic plateau value $\tilde{\rho}_\infty$ dominates over the density peak $\eta$, the width $1/\gamma$ can be considered arbitrarily small. Instead, $\gamma_{\max} \approx 3 + 3\sqrt{2\mathrm{r}} + 15\mathrm{r}/4$ for $\mathrm{r} \to 0$. Hence, whenever $\eta \gg \tilde{\rho}_\infty$, the minimum width $1/\gamma_{\max}$ approaches the upper bound value $1/\gamma_{\min}$. Given the $\alpha$-reversal symmetry of $\tilde\rho_\phi$, the NEC constrains the rapidity of the field energy density variations, so that we can either describe the case of a narrow perturbation, whose intensity is negligible compared to the asymptotic inflaton kinetic energy, or a huge density increase/decrease that occurs during a wide $\Delta\alpha$ window. The case of a strong and fast kick in $\tilde\rho_\phi(\alpha)$ requires a ghost behavior of the scalar field. In Fig. \ref{fig:2}, we show the reconstructed scalar field potential $U(\phi)$ related to different choices of $\gamma,\tilde{\rho}_\infty/\eta$. This result, achieved through numerical integration of Eqs. (\ref{eq-III:reconstruction}), shows that the main features of the scalar field self-interaction potential that yield an effective $\tilde\rho_\phi(\alpha)$ with $\gamma_{\min} < \gamma \leq \gamma_{\max}$ are the following:
\begin{itemize}
    \item[i)] $U(\phi)$ vanishes asymptotically for $|\phi| \to \infty$, where the scalar field can be considered free. Therefore, $\tilde{\rho}_\infty$ is proportional to the initial kinetic energy contribution of the inflaton field $p^2_{\phi,\infty}$, i.e., $\tilde{\rho}_\infty = 6p_{\phi,\infty}^2/\mathcal{K}$.
    \item[ii)] The profile of $\tilde\rho_\phi(\alpha)$ is generated by a negative well in $U(\phi)$ with minimum $U_{\min}$, followed by a positive bump with maximum $U_{\max}$. The reason why $|U_{\min}|<U_{\max}$ is that the scalar field potential must compensate for the increase in the total energy $p_\alpha^2$, given by the preceding ekpyrotic-like phase, but in a smaller volume due to the prefactor $\exp(6\alpha)$. For the same reason, $\partial_\alpha\tilde\rho_\phi$ must vanish sufficiently fast, or the scalar field potential would be required to either approach a constant value or to supply an always increasing amount of energy to realize such an adiabatic decrease.
\end{itemize}

\section{\label{sec:BIWDW} Bianchi I Universe in WDW theory}
Now, we move to the WDW quantization of the Bianchi I model in the presence of an effective energy density in the form of Eq. (\ref{eq-III:rho_sech}). For the minisuperspace variables and their conjugate momenta, we choose the usual representation $\hat q^a \Psi = q^a \Psi\,,\ \hat{p}_a \Psi = -i\partial_a \Psi$. By choosing a conformal ordering, the scalar constraint in Eq. (\ref{eq-II:ham-constr}) is promoted to the Klein-Gordon-like WDW equation $\hat{\mathcal H}\Psi=0$, i.e., in $\hbar=c=G=1$ units,
\begin{equation}
    [\partial^2_\alpha-\partial^2_+ - \partial_-^2 +\tilde \rho_\phi (\alpha)]\Psi(\alpha,\bm{\beta})=0\,,
    \label{eq-IV:wdw-complete}%
\end{equation}
with $\bm \beta\equiv(\beta_+,\beta_-)$. Here, the signature of the Lorentzian mini-supermetric leads us to consider $\alpha$ as the internal clock of the system. This equation preserves the following KG-like inner product
\begin{equation}
    (\Psi_1,\Psi_2)=-i\int_{\mathbb{R}^2} d^2\beta [\Psi_1^* \partial_\alpha\Psi_2 - (\partial_\alpha \Psi_1^*)\Psi_2]\,.
    \label{eq-IV:kg-inner-prod}%
\end{equation}
In the $|\alpha| \to \infty$ limit, the WDW equation reduces to the free Bianchi I equation
\begin{equation}
    [\partial^2_\alpha-\partial^2_+ - \partial_-^2 + \tilde{\rho}_\infty]\psi(\alpha,\bm \beta)=0\,,
\end{equation}
admitting the following set of orthogonal solutions
\begin{equation}
    f_{\bm{k}}^\pm (\alpha,\bm{\beta}) = \frac{e^{\pm i\omega_k\alpha +i \bm{k} \cdot \bm{\beta}}}{2\pi \sqrt{2\omega_{k}}}\,,
    \label{eq-IV:BI-plane-waves}%
\end{equation}
where $\bm k \equiv (k_+,k_-)$ and $\omega_{k} = \sqrt{k^2 + \tilde{\rho}_\infty},\ k^2 \equiv k_+^2 +k_-^2$. In particular, these solutions satisfy these relations with respect to the inner product in Eq. (\ref{eq-IV:kg-inner-prod})
\begin{equation}
    (f_{\bm k'}^\pm\,,\, f_{\bm k}^\pm)=\pm\delta^{(2)}(\bm k'- \bm k)\,, \qquad (f_{\bm k'}^\pm\,,\, f_{\bm k}^\mp)=0\,.
\end{equation}
Under the ansatz $\Psi=\varphi(\alpha) e^{i\bm k \cdot \bm \beta}$, and by making explicit the form in Eq. (\ref{eq-III:rho_sech}), Eq. (\ref{eq-IV:wdw-complete}) becomes
\begin{equation}
    [\partial^2_\alpha +k^2 + \tilde{\rho}_\infty + \eta\, \text{sech}^2(\gamma \alpha)]\varphi(\alpha) = 0\,.
\end{equation}
The equation above can be recast in the form of an associated Legendre equation \cite{NIST:DLMF} through the variable transformation $z(\alpha)=-\tanh(\gamma \alpha)$. Thus, a general solution of it is 
\begin{equation}
    \varphi(\alpha)=c_+ \mathrm{P}^{-\epsilon_k}_\nu(z) + c_- \mathrm{P}^{-\epsilon_{k}}_\nu(-z)\,.
    \label{eq-IV:alpha-complete-sol}%
\end{equation}
Here, $\mathrm{P}^{-\epsilon_k}_\nu(\pm z)$ are Ferrers functions of the first kind \cite{NIST:DLMF}, $\epsilon_k\equiv i\omega_k/\gamma$, $\nu \equiv \frac{1}{2}(-1+\sqrt{1+4\eta/\gamma^2})$ and $c_\pm$ are constants. Let us define the independent modes $u^\pm_{\epsilon,\nu}\equiv c_\pm \mathrm{P}^{-\epsilon_\mathbf{k}}_\nu(\pm z)$ and $F^\pm_{\bm k,\nu} =u^\pm_{\epsilon,\nu}e^{i\bm k \cdot \bm \beta}$. With respect to the KG-like inner product, the solutions $F^\pm_{\bm k,\nu}$ satisfy the relations
\begin{subequations}
    \begin{equation}
        (F^\pm_{\bm k',\nu}\,,\,F^\pm_{\bm k,\nu})=\mp i8\pi\gamma|c_\pm|^2 \sin(\pi\epsilon_k) \delta^{(2)}(\bm k' - \bm k)\,,
    \end{equation}
    \begin{equation}
        (F^\pm_{\bm k',\nu}\,,\,F^\mp_{\bm k,\nu})=\mp i 8\pi\gamma c_\pm^* c_\mp \sin(\pi\nu) \delta^{(2)}(\bm k' - \bm k)\,.
    \end{equation}
    \label{eq-IV:complete-sol-innerprod}%
\end{subequations}
Notice that these quantities are $\alpha$-independent, as expected, and that the solutions are non-orthogonal except in the case $\nu \in \mathbb{N}\backslash \{ 0 \}$. This is because the solutions $F^\pm_{\bm k,\nu}$ are some superposition of $f^\pm_{\bm{k}}$, at least in some interval of the internal time $\alpha$. To better interpret these solutions, we check the asymptotic behavior for $z,-z \to 1^-$, i.e.,
    \begin{equation}
        u^\pm_{\epsilon,\nu} \xrightarrow[\alpha \to \mp\infty]{}c_\pm\frac{e^{\pm i\omega_{k}\alpha}}{\Gamma(1+i\omega_{k}/\gamma)}\,,
        \label{eq-IV:ferrer-asymptotics-I}%
    \end{equation}
and we find that the solutions $F^\pm_{\bm k, \nu}$ are proportional to a free positive frequency state near the cosmological singularity and to a free negative frequency state at $\alpha \to +\infty$, respectively. By choosing $c_\pm = \Gamma(1+i\omega_{k}/\gamma)/(2\pi\sqrt{2\omega_{k}})$, up to a phase, we recover the normalization of Eq. (\ref{eq-IV:BI-plane-waves}). On the other hand, we will later show that $F^\pm_{\bm k, \nu}$ solutions are a superposition of both positive and negative frequency free states in the opposite limits. Since the complete solutions of the interacting WDW equation are available, the transition amplitudes induced by the effective energy density can be read directly from it, after imposing the appropriate boundary conditions through the choice of the coefficients $c_\pm$.

\section{\label{sec:rqtaim} Relativistic quantum transition amplitudes for independent modes}
\begin{figure}
    \centering
    \includegraphics[width=1\linewidth]{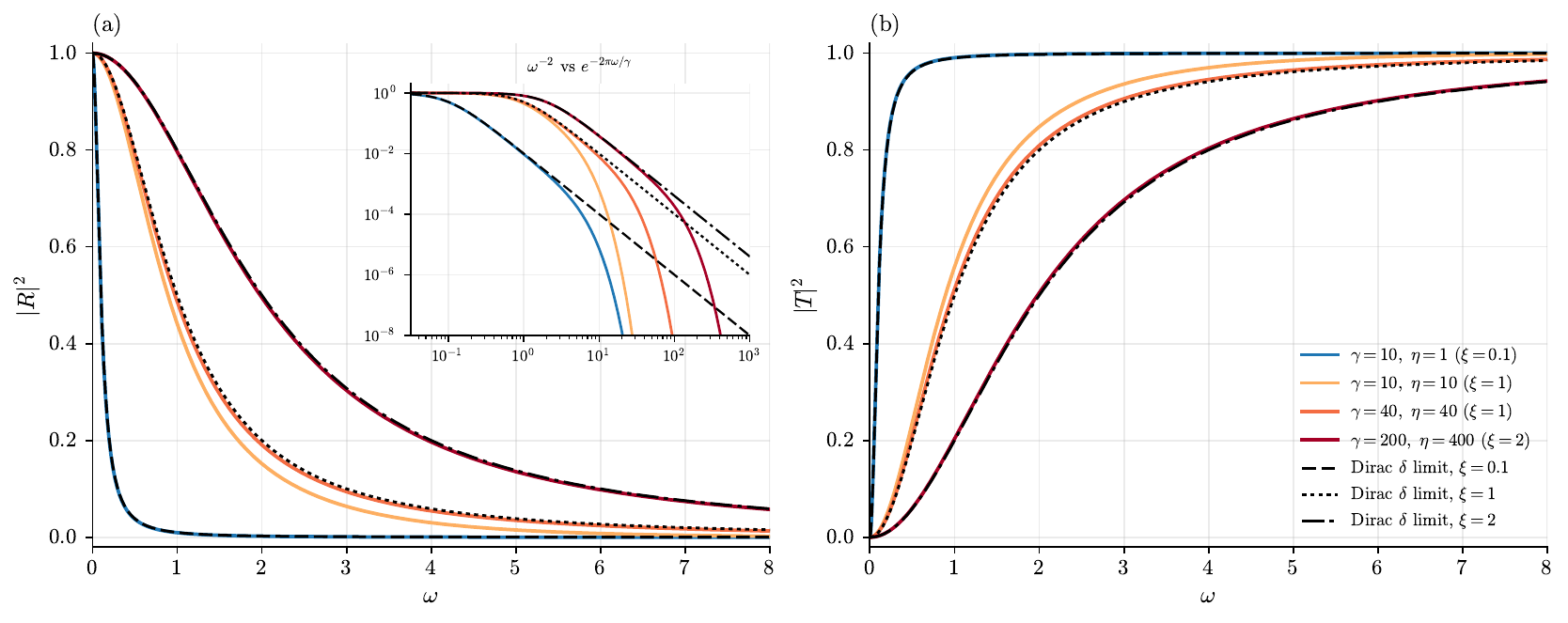}
    \caption{Plot of the probabilities of both the Bounce (panel (a)) and the collapse (panel (b)) transitions, as functions of the incoming $\omega_k$ (in general $\omega_k \geq \sqrt{\tilde{\rho}_\infty}$, here left free). Solid lines correspond to different choices of the density parameters $\eta,\gamma$, while dash/dash-dotted lines represent transition probabilities in the Dirac delta limit (see Eq. (\ref{eq-V:R-T-abs-dirac})). In panel (a), we also show the comparison at high values of $\omega_k$ between the exact Bounce probability and its Dirac delta limit. }
    \label{fig:3}
\end{figure}

We now show how to choose the coefficients $c_\pm$ in Eq. (\ref{eq-IV:alpha-complete-sol}) properly, in order to read off the transition amplitudes of a single-frequency incoming state interacting with the effective potential. Let us recall the Feynman interpretation of the frequency splitting of the free solutions in Eq. (\ref{eq-IV:BI-plane-waves}). First, the solutions $f^\pm_{\bm k}$ are eigenstates of the momentum operators $\hat p_\alpha,\hat p_\pm$, with eigenvalues $\pm\omega_{k}, k_\pm$ respectively. Here, $\alpha$ plays the role of the internal clock, and $\omega_{k}$ of the ``energy'' of the system. In the Feynman interpretation, the frequency sign distinguishes between forward- and backward-propagating solutions with respect to $\alpha$. Recalling from the classical Hamilton's equation $\dot\alpha \propto -p_\alpha$, we say that positive frequency states represent a collapsing Universe ($\alpha:+\infty \to -\infty$) while negative frequency states represent an expansion ($\alpha: -\infty \to +\infty$). Notice that expansion and contraction states $f^\pm_{\bm k}$ are orthogonal, so that the probability of transitioning from a collapsing state to an expanding one is zero a priori in the absence of interaction or of specific singularity-avoidance boundary conditions \cite{DeWitt:1967yk,GielenTurok2016,GielenMenendezPidal2020}. From Eqs. (\ref{eq-IV:alpha-complete-sol}) and (\ref{eq-IV:ferrer-asymptotics-I}), it is clear that the effective potential $\tilde\rho_\phi$ puts the Universe in a superposition of both expanding and contracting states, and we are interested in computing the probability of the Quantum Big Bounce for this case. Let us define the asymptotic states of the quantum transition we are going to describe. We consider a purely collapsing state $f^+_{\bm k}$ as our incident state, propagating from $\alpha \to +\infty$ back to the singularity. When interacting with the energy density $\rho_\phi$, the Universe can either land on a state that keeps collapsing towards the singularity or bounce off to an expanding solution. Therefore, we expect the interacting state to be a mixture of the initial collapsing state and the reflected expanding state at $\alpha \to +\infty$, while only the transmitted positive frequency components are present near the singularity. In fact, negative frequency components at $\alpha \to -\infty$ would correspond to an additional initial state propagating from the singularity. To ensure a single Universe interpretation of this scattering, we need to impose that only positive frequency components are present near the singularity. In light of Eq. (\ref{eq-IV:ferrer-asymptotics-I}), this condition translates to setting $c_-=0$. Therefore, the interacting state is simply $F^+_{\bm k, \nu}$. The asymptotic behavior of this state far from the singularity can be obtained from the connection formula for Ferrers functions \cite{NIST:DLMF} 
\begin{equation}
    \mathrm{P}^{-\epsilon_k}_\nu (z) = \frac{\sin{(\pi\nu)}}{\sin{(\pi\epsilon_k)}} \mathrm{P}^{-\epsilon_k}_\nu (-z)-\frac{\Gamma(\nu-\epsilon_k+1)\sin{[\pi(\nu-\epsilon_k)]}}{\Gamma(\nu+\epsilon_k+1)\sin{(\pi \epsilon_k)}}\mathrm{P}^{\epsilon_k}_\nu (-z)\,,
    \label{eq-V:ferrer-connection-formula}%
\end{equation}
so that our selected state is a superposition of positive and negative frequency modes far from the singularity, in the light of Eq. (\ref{eq-IV:ferrer-asymptotics-I}). Now, let us choose the constant $c_+$ to be
\begin{equation}
    c_+\equiv-\frac{\Gamma(1-\epsilon_k)}{2\pi\sqrt{2\omega_{k}}}\frac{\Gamma(\nu+\epsilon_k+1)}{\Gamma(\nu-\epsilon_k+1)}\frac{\sin(\pi\epsilon_k)}{\sin[\pi (\nu-\epsilon_k)]}\,.
\end{equation}
By combining the equation above with Eqs. (\ref{eq-IV:ferrer-asymptotics-I}) and (\ref{eq-V:ferrer-connection-formula}), it is possible to show that our interacting mode admits the following asymptotic expansion
\begin{subequations}
    \begin{equation}
        F^+_{\bm k,\nu} \xrightarrow[\alpha \to+\infty]{} f^+_{\bm k} + R_\nu({\bm k}) f^-_{\bm k}\,,
    \end{equation}
    \begin{equation}
        F^+_{\bm k,\nu} \xrightarrow[\alpha \to-\infty]{} T_\nu({\bm k})f^+_{\bm k}\,,
    \end{equation}
\end{subequations}
where $T_\nu,R_\nu$ are the transmission and reflection coefficients, respectively. The above expansion is indeed the one needed for describing relativistic quantum scattering. Asymptotically far from the singularity, we find the incident collapsing state $f_{\bm k}^+$ and the reflected expanding component $f^-_{\bm k}$. Therefore, $R_\nu$ corresponds to the transition amplitude of a Big Bounce process. For $\alpha \to -\infty$, instead, we find only the transmitted positive-frequency component that keeps collapsing towards the singularity. In this way, we can compute the scattering matrix coefficients for an initially collapsing Universe directly from the definition 
\begin{equation}
    \mathcal{S}_{\bm{k',k}}^{\pm,+} = \pm\lim_{\alpha \to \mp \infty}(f^\pm_{\bm k'},F^+_{\bm k,\nu})\,,
\end{equation}
i.e.,
\begin{equation}
    \mathcal{S}^{+,+}_{\bm{k',k}} = T_\nu({\bm k})\delta^{(2)}(\bm{k'-k})\,, \quad \mathcal{S}^{-,+}_{\bm{k',k}} = R_\nu({\bm k})\delta^{(2)}(\bm{k'-k})\,.
    \label{eq-V:smatrix-independent}%
\end{equation}
The conservation of the KG-like product in Eq. (\ref{eq-IV:kg-inner-prod}) ensures the unitarity relation for scattering matrix coefficients 
\begin{equation}
    |T_\nu({\bm k})|^2 +|R_\nu({\bm k})|^2=1\,,\quad \forall \bm k\in \mathbb{R}^2\,.
    \label{eq-V:norm-conservatio-unitarity}%
\end{equation}
The explicit expressions for the transmission and reflection coefficients are
\begin{subequations}
    \begin{equation}
        R_\nu({\bm k}) = -\frac{\Gamma(1-\epsilon_k)}{\Gamma(1+\epsilon_k)}\frac{\Gamma(\nu + \epsilon_k +1)}{\Gamma(\nu - \epsilon_k+1)}\frac{\sin(\pi\nu)}{\sin[\pi(\nu-\epsilon_k)]}\,,
    \end{equation}
    \begin{equation}
        T_\nu({\bm k}) = -\frac{\Gamma(1-\epsilon_k)}{\Gamma(1+\epsilon_k)}\frac{\Gamma(\nu + \epsilon_k +1)}{\Gamma(\nu - \epsilon_k+1)}\frac{\sin(\pi\epsilon_k)}{\sin[\pi(\nu-\epsilon_k)]}\,,
    \end{equation}
    \label{eq-V:R-T-complete}%
\end{subequations}
while their absolute value squared reads as
\begin{subequations}
    \begin{equation}
        |R_\nu({\bm k})|^2 = \frac{\sin^2(\pi\nu)}{\sin^2(\pi \nu)+\sinh^2(\pi\omega_{k}/\gamma)}\,,
    \end{equation}
    \begin{equation}
        |T_\nu({\bm k})|^2 = \frac{\sinh^2(\pi\omega_{k}/\gamma)}{\sin^2(\pi \nu)+\sinh^2(\pi\omega_{k}/\gamma)}\,.
    \end{equation}
    \label{eq-V:R-T-abs-complete}%
\end{subequations}
Notice that the above quantities automatically satisfy Eq. (\ref{eq-V:norm-conservatio-unitarity}). Let us comment on the properties of the obtained transition amplitudes. First, in the low-energy limit $\omega_{k} \to 0$, $|R_\nu|^2 \to 1\,,\ |T_\nu|^2 \to 0$, and the Bounce is the dominant outcome of the process. Notice that the scalar field asymptotic kinetic energy puts an energy lower bound $\omega_\text{min} =\sqrt{\tilde{\rho}_\infty}$. Vice versa, in the high-energy limit $\omega_{k} \to \infty$, the Universe becomes insensitive to the interaction, since $|R_\nu|^2 \to 0\,,\ |T_\nu|^2 \to 1$. In general, the two processes have an equal probability at $\omega_{th} =(\gamma/\pi) \sinh^{-1}|\sin(\pi \nu)|\leq (\gamma/\pi) \log(1+\sqrt2)$. The details about the link between these two phases depend on the specific effective density parameters $\eta,\gamma$. We can distinguish the following cases
\begin{itemize}
    \item ${\bm \gamma \gg 1\,,\ \eta \ll 1}$: The effective density represents a fast perturbative energy variation. The Big Bounce amplitude is completely suppressed except for very low-energy states. The potential is not strong enough to mediate a Bounce transition at high energies.
    
    \item ${\bm \gamma \gg 1\,,\ \eta \gg 1}$: This is the case of a fast non-perturbative energy density variation, approaching the Dirac delta limit $\tilde{\rho}_\phi \to \tilde\rho_\infty + (2\eta/\gamma) \delta(\alpha)$ for $\eta,\gamma \to \infty$. Let us define $\xi\equiv\eta/\gamma$, and notice that $\nu \approx \xi/\gamma\,,\ \sinh^2(\pi \omega_{k}/\gamma) \approx \pi^2\omega^2_{k}/\gamma^2$ for $\omega_{k}\,,\, \xi \ll \gamma$. The transition amplitudes in Eqs. (\ref{eq-V:R-T-abs-complete}) reduce to
    \begin{subequations}
        \begin{equation}
        |R_\nu({\bm k})|^2 \approx \frac{\xi^2}{\xi^2+\omega^2_{k}}\,,
    \end{equation}
    \begin{equation}
        |T_\nu({\bm k})|^2 \approx \frac{\omega^2_{k}}{\xi^2+\omega_{k}^2}\,.
    \end{equation}
    \label{eq-V:R-T-abs-dirac}%
    \end{subequations}
    Here, as long as $\omega_{k} < \xi$, the Bounce transition is favored. At $\omega_{k} = \xi$, both outcomes share the same probability, while the transmission probability becomes dominant again when $\omega_{k} > \xi$. Hence, the Bounce probability can still be relevant at high energies for $\xi$ values large enough.
    
    \item $\nu \in \mathbb N$: Whenever $\eta/\gamma^2 = n(n+1)\,,\ n \geq 1$, the coefficient $\nu$ takes the value of an integer $n$. For such values, the interaction becomes transparent, and the transition probabilities reduce to $|R_n|^2=0\,,\ |T_n|^2=1$. 
\end{itemize}
In Fig. \ref{fig:3}, we show the plot of the transition probabilities $|R_\nu|^2$ and $|T_\nu|^2$ over the initial energy $\omega_{k}$ for these asymptotic regimes. In light of the above considerations, we can conclude that the Universe has a non-negligible probability of performing a Big Bounce transition only for low-energy states, except for the Dirac delta limit of the effective energy density $\tilde \rho _\phi$. For such a limit, it is possible to extend the energy range in which the Bounce represents the dominant contribution.
It is clear that the set of states that are likely to perform a Quantum Big Bounce is at its largest when the effective energy density is so strong and steep that the Universe feels it as ``discontinuous''. The limiting case is that of a Dirac profile, which introduces a kick, a discontinuity in $\partial_\alpha \Psi$. But such a scenario requires at least a phantom phase in the Universe dynamics, as argued in Sec. \ref{sec:PFBI}. Therefore, as long as the interaction term appearing in the WDW equation violates the Dominant Energy Condition only, and it is characterized by a smooth profile, the Bounce probability at high energies is exponentially suppressed, as in \cite{LoFranco:2024nss}. 

\section{\label{sec:BIUls}Bianchi I Universe localized states}
\begin{figure}
    \centering
    \includegraphics[width=1\linewidth]{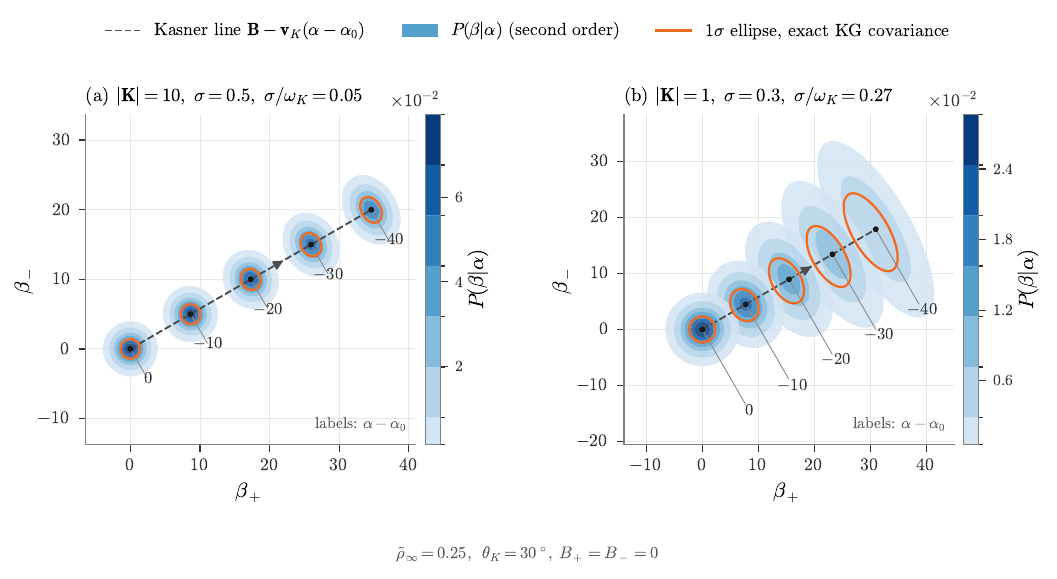}
    \caption{Plot of the anisotropies' conditional probability density at different values of the internal time interval $(\alpha-\alpha_0)$. A collapsing (positive frequency) state with anisotropy momentum of modulus $|\bm K|$ and angle with respect to the $\beta_+$-horizontal $\theta_K$ is considered. The blue heatmap shows the probability density computed up to $O(\sigma^3 \Delta\alpha/\omega_{K}^2)$ corrections. The orange curve denotes the $1\sigma$ covariance ellipses of the exact KG density, centered on its mean
    with semi-axes equal to its rms widths. The dashed grey line represents the classical Kasner trajectory. In panel (a), we show the evolution of a semiclassical state compared to that which quickly delocalizes (panel (b)).}
    \label{fig:4}
\end{figure}

While the transition amplitudes computed in the previous section surely provide insights into the momentum exchange in these processes, the states actually describing the Universe shall be localized in both momentum and minisuperspace coordinates, as is customary in Quantum Cosmology. Hence, we now introduce the overcomplete set of asymptotically free localized states
\begin{equation}
    \psi^{\pm;\alpha_0,\bm \sigma}_{\bm K,\bm B} =\int_{\mathbb R^2} d^2 k\ A^{\alpha_0,\bm \sigma}_{\bm K,\bm B}(\bm k) f^\pm_{\bm k}\,,
    \label{eq-VI:def-wave-packets}
\end{equation}
with the Gaussian momentum distribution
\begin{equation}
    A_{\bm K,\bm B}^{\alpha_0,\bm \sigma}(\bm k) = N(\bm \sigma) e^{-\frac{(k_+ - K_+)^2}{2\sigma_+^2}-\frac{(k_- - K_-)^2}{2\sigma_-^2}-i\bm k \cdot \bm B-i\omega_{k} \alpha_0}\,.
    \label{eq-VI:gaussian-weights}%
\end{equation}
Here, $N(\bm \sigma)\equiv (\pi \sigma_+\sigma_-)^{-1/2}$, $\bm K \equiv (K_+,K_-)$ contains the $\hat{p}_\pm$ mean values, $\bm B\equiv (B_+,B_-)$ and $\alpha_0$ determine around which point of the $\beta_+-\beta_-$ plane the states are initially localized at the ``instant'' $\alpha_0$, while $\bm \sigma \equiv (\sigma_+,\sigma_-)$ contains the uncertainty over momentum space. Notice that for this choice of wave packets, positive and negative frequency states are initially localized at $\alpha=\alpha_0$ and $\alpha=-\alpha_0$, respectively. With respect to the KG-like inner product in Eq. (\ref{eq-IV:kg-inner-prod}), the norm of these states is $(\psi^{\pm;\alpha_0, \bm \sigma}_{\bm{K,B}}, \psi^{\pm;\alpha_0, \bm \sigma}_{\bm{K,B}})=\pm 1$. Moreover, one can easily verify that the Gaussian weights in Eq. (\ref{eq-VI:gaussian-weights}) satisfy a completeness relation at $\alpha_0,\bm \sigma$ fixed, i.e.,
\begin{equation}
    \int_{\mathbb R^2}\frac{d^2Kd^2B}{(2\pi)^2}A^{\alpha_0,\bm \sigma}_{\bm K,\bm B}(\bm k')^* A^{\alpha_0,\bm \sigma}_{\bm K,\bm B}(\bm k) = \delta^{(2)}(\bm k' - \bm k)\,.
\end{equation}
Due to this property, we can use this set as a non-orthogonal basis for the scattering process, keeping a probabilistic interpretation of the S-matrix coefficients. We now consider the current density induced by the KG-like inner product computed over $\psi_{\bm K, \bm B}^{\pm;\alpha_0,\bm \sigma}$
\begin{equation}
    P(\bm \beta |\alpha) \equiv \mp i (\psi_{\bm K, \bm B}^{\pm;\alpha_0,\bm \sigma})^* \overleftrightarrow{\partial}_\alpha \psi_{\bm K, \bm B}^{\pm;\alpha_0,\bm \sigma}\,.
    \label{eq-VI:KG-current-density}%
\end{equation}
It is a well-known fact that the above density is in general non-positive definite, even for frequency-split wave packets. However, in \cite{Giovannetti:2022qje}, it has been argued that the KG current can be interpreted as the probability density of the Universe being localized around $\bm \beta$ at some fixed time $\alpha$, as long as it is restricted to states whose momentum distribution is very narrow around a central frequency. With respect to our wave packet profile definition in Eq. (\ref{eq-VI:gaussian-weights}), this condition restricts us to consider those states such that $\bm \sigma \ll \omega_{K}$. We now provide an approximate expression of Eq. (\ref{eq-VI:KG-current-density}) in this regime (see App. \ref{app:kg}). Without much loss of generality, we restrict our attention to positive frequency states (collapsing states), and we fix $\sigma_+=\sigma_-=\sigma$. By combining Eq. (\ref{eq-VI:def-wave-packets}) with Eq. (\ref{eq-VI:KG-current-density}), the anisotropy probability density reads as
\begin{equation}
    P(\bm \beta|\alpha)=\int d^2k\,d^2k'\frac{\omega_k+\omega_{k'}}{(2\pi)^2\sqrt{4\omega_k\omega_{k'}}}A_{\bm K,\bm B}^{\alpha_0,\sigma}(k')^*A_{\bm K,\bm B}^{\alpha_0,\sigma}(k) e^{i(\omega_k-\omega_{k'})\alpha+i(\bm k-\bm k ')\cdot \bm \beta}\,.
\end{equation}
The factor $G_{\omega',\omega} \equiv (\omega_k+\omega_{k'})/\sqrt{4\omega_k \omega_{k'}}$ is peculiar to the KG product, and the usual $L^2(\mathbb{R}^2)$ density is recovered when it approaches the unit value. When $\sigma$ is small enough, the Gaussian weights in Eq. (\ref{eq-VI:gaussian-weights}) have non-negligible support only for $|\bm k -\bm K| \lesssim \sigma$. Thus, we can expand the factor $G_{\omega',\omega}$ and the slowly varying phase term $(\omega_{k}-\omega_{k'})\Delta\alpha\,,\ \Delta\alpha\equiv\alpha-\alpha_0$ around the central value. Regarding the former, we find $G_{\omega',\omega} \approx 1+O(\sigma^2/\omega^2_{K})$, in agreement with \cite{Giovannetti:2022qje}. Now let us define $\bm q \equiv (\bm k' + \bm k)/2-\bm K\,,\ \Delta \bm k \equiv \bm k - \bm k'$. The frequency difference term is then expanded as
\begin{equation}
    (\omega_{k}-\omega_{k'})\Delta\alpha \approx \bm v_{K}\cdot\Delta\bm k\Delta\alpha + \bm q^T \hat{\bm J} \Delta \bm k\Delta \alpha+O(\sigma^3\Delta \alpha/\omega_{K}^2),    
\end{equation}
 where $\bm v_K \equiv \bm K/\omega_K$ is the semiclassical analogue of the anisotropy velocity, and $\hat{\bm J}\equiv (\mathbb{I} -\bm v_{\bm K}\bm v_{\bm K}^T)/\omega_{K}$. In light of this expansion, we can distinguish the following regimes:
\begin{itemize}
    \item {\bf Semiclassical regime $|\Delta \alpha| \ll \omega_{K}/\sigma^2$:} Here, the expression of the probability density of the Universe localization reduces to 
    \begin{equation}
        P(\bm \beta|\alpha) \approx \frac{\sigma^2}{\pi}\exp{-\sigma^2[\bm \beta - \bm \beta_{cl}(\alpha)]^2}\,,
    \end{equation}
with $\bm \beta_{cl}(\alpha)\equiv \bm B - \bm v_{K}\Delta\alpha$ being the classical Kasner trajectory. Therefore, the Universe's conditional evolution is concentrated near the classical trajectory, with a constant localization that depends on the fixed initial $\sigma$. By noticing that an interval $\Delta\alpha \gtrsim (\sigma v_K)^{-1}$ is at least needed for the trajectory to exit the wave packet spread in anisotropy space, those states such that $\omega_{K}/\sigma \gg v_K^{-1}$ maximize the relational time interval in which they are well localized around the classical trajectory. If we want the Universe also to be initially sharply localized, i.e. $\sigma \gg 1$, then the mean momentum $\bm K$ should be consequently large enough, making contact with Misner's notion of {\it high occupation-number states} \cite{misner_qc1,LoFranco:2025myd}.  

\item {\bf Quantum regime $|\Delta \alpha| \gtrsim \omega_{K}/\sigma^2$:} After some relational time interval, higher-order terms of the non-linear dispersion relation $\omega_k$ become relevant, and the Universe starts to delocalize. When neglecting $O(\sigma^3 \Delta\alpha/\omega_{K}^2)$ terms, the KG probability density is
\begin{subequations}
    \begin{equation}
        P(\bm \beta|\alpha) \approx \frac{\sigma^2}{\pi\sqrt{(1+4\Sigma^2_\parallel)(1+4\Sigma^2_\perp)}} \exp{-\frac{\sigma^2 [\bm \beta -\bm \beta_{cl}(\alpha)]^2_\perp}{1+4\Sigma_\perp^2}-\frac{\sigma^2 [\bm \beta -\bm \beta_{cl}(\alpha)]^2_\parallel}{1+4\Sigma_\parallel^2}}\,,
    \end{equation}
    \begin{equation}
        \Sigma_\perp =\frac{\sigma^2 |\Delta \alpha|}{2\omega_K}\,,\quad \Sigma_\parallel =\frac{\sigma^2 \tilde{\rho}_\infty|\Delta \alpha|}{2\omega^3_K}\,.
    \end{equation}
\end{subequations}
Here the subscripts $\perp, \parallel$ denote the components perpendicular and parallel to the anisotropy velocity $\bm v_K$, respectively. It is immediate to notice that the dynamical anisotropy localization $\bm \Sigma(\alpha)$ grows unboundedly together with $|\Delta\alpha|$. Hence, sooner or later, the Bianchi I Universe cannot be regarded as localized along the classical Kasner trajectory, and exhibits explicit quantum features.
\end{itemize}
In Fig. \ref{fig:4}, we show a plot of the anisotropy probability density conditioned at several times, showing both the semiclassical and delocalization regimes of the Universe. So far, we have provided a characterization of Bianchi I Universe localized states in the KG interpretation of the WDW equation, showing that the KG current density can be directly interpreted as the $\bm \beta$ probability density conditioned by the relational clock reading $\alpha$ as long as $\omega_K/\sigma \gg 1$. In general, frequency mixing effects, which can arise also for states restricted to a single frequency sector, prevent the anisotropy operators' multiplicative representation $\hat{\bm \beta}\Psi=\bm \beta \Psi$ from preserving the fixed-frequency subspace \cite{NewtonWigner1949}. The requirement of a small relative dispersion over momentum space coincides with that for states to admit a reasonably long enough semiclassical phase before delocalizing. However, when an effective energy density is present, and, in general, the relational time translation symmetry is broken, the Universe unavoidably ends in a frequency-mixed state that does not admit a trivial conditioned evolution description as the semiclassical one. A notion of dynamical evolution is instead recovered through the scattering operator constructed from the Feynman propagator, which naturally describes the different relational time flows of the two frequency sectors.

\section{\label{sec:tals} Transition amplitudes for localized states}
\begin{figure}
    \centering
    \includegraphics[width=1\linewidth]{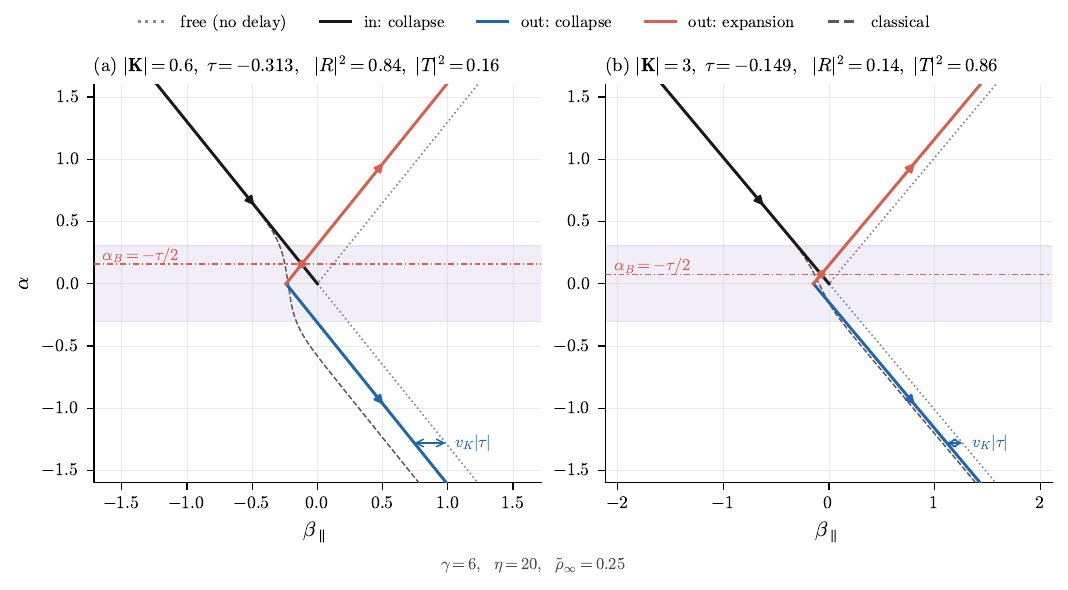}
    \caption{Semiclassical representation of the Big Bounce and collapse transitions. Solid lines represent the relational time evolution of the $\beta_{cl}(\alpha)$ parallel component of both incoming and outgoing states, given that $\beta_{out}(\alpha)=\beta_{in}(\alpha-\tau)$. The undelayed trajectories are also shown as dotted lines. The grey background limits the time interval during which $\tilde\rho_\phi \geq \tilde{\rho}_\infty+ \eta/10$, while the dashed line represents the classical collapsing trajectory. Parameters chosen for visibility, independently of a ghost-free scalar field realization.}
    \label{fig:5}
\end{figure}

We now move to compute the transition amplitudes induced by the effective energy density $\rho_\phi(\alpha)$ for localized states. The asymptotic in and out states are in the form of Eq. (\ref{eq-VI:def-wave-packets}), hence characterized by a mean anisotropy momentum vector $\bm K$ and the related dispersion $\bm \sigma$, plus the initial localization in both anisotropy space and relational time, i.e., $\bm B,\alpha_0$. For the following steps, let us introduce the shorthand notation for wave packet parameters $\bm \Upsilon \equiv (\bm K, \bm B)$, measure $d\Upsilon \equiv (2 \pi)^{-2} d^2K\,d^2B$, and reflection-transmission coefficients $S^{+,+}_{\bm k}\equiv T_\nu(\bm k)\,,\ S^{-,+}_{\bm k}\equiv R_\nu(\bm k)$. The transition amplitudes for localized states can be computed straightforwardly from the independent mode amplitudes in Eq. (\ref{eq-V:R-T-complete}) as
\begin{equation}
    S^{\pm,+}_{\bm \Upsilon',\alpha_0';\bm \Upsilon,\alpha_0} = \int d^2k\, A^*_{\bm \Upsilon', \alpha_0',\bm \sigma}(\bm k)  S^{\pm,+}_{\bm k} A_{\bm \Upsilon, \alpha_0,\bm \sigma}(\bm k)\,.
    \label{eq-VII:smatrix-4-wp}%
\end{equation}
In continuity with the previous section, we have fixed the initial and final localization to the same value $\sigma$, and we will omit it in the notation. From these quantities, we can investigate the dynamical transitions in terms of their dependence on wave packet parameters. Hence, let us define the total Big Bounce and the collapse probabilities as $\mathcal{P}_{B} \equiv\int d\Upsilon' |S^{-,+}_{\bm \Upsilon',\alpha_0';\bm \Upsilon,\alpha_0}|^2$ and $\mathcal{P}_{C} \equiv\int d\Upsilon' |S^{+,+}_{\bm \Upsilon',\alpha_0';\bm \Upsilon,\alpha_0}|^2$, respectively. By direct computation, we find that (see App. \ref{app:amplitudes})
\begin{subequations}
    \begin{equation}
        \mathcal{P}_{B}=\int d^2k\, |A_{\Upsilon,\alpha_0,\sigma}(\bm k)|^2 |R_\nu(\bm k)|^2\,,
    \end{equation}
    \begin{equation}
        \mathcal{P}_{C}=\int d^2k\, |A_{\Upsilon,\alpha_0,\sigma}(\bm k)|^2 |T_\nu(\bm k)|^2\,,
    \end{equation}
    \begin{equation}
        \mathcal{P}_B + \mathcal{P}_C =1\,.
    \end{equation}
\end{subequations}
Notice that the last equation corresponds to the conservation of the KG current. It is clear, in light of Eq. (\ref{eq-VI:gaussian-weights}), that total probabilities depend neither on the initial minisuperspace position $\bm B,\alpha_0$ nor on the instant at which the outgoing Universe is maximally localized $\alpha_0'$. Likewise, the outgoing $\bm K'$ distributions, defined as $dP_{B/C}/d\bm K' \equiv \int \frac{d^2B'}{(2\pi)^2} |S^{\mp,+}_{\bm \Upsilon',\alpha_0';\bm \Upsilon,\alpha_0}|^2$, are independent of them. Hence, the relevant quantities controlling the dynamical transitions appear to be momentum mean values $\bm K$ and their associated uncertainty $\sigma$. Now, although Eqs. (\ref{eq-VII:smatrix-4-wp}) have no known closed analytical form, we investigate their behavior in the small $\sigma$ regime. First, let us define the following quantities: $\overline{\bm{K}}\equiv (\bm K + \bm K')/2\,,\ \Delta\bm K \equiv \bm K'- \bm K\,,\ \Delta \bm B\equiv \bm B' - \bm B$, and $\Delta \alpha_0 \equiv \alpha_0 - \alpha_0'$. In the case $\sigma_+=\sigma_-=\sigma$, it is possible to show that Eqs. (\ref{eq-VII:smatrix-4-wp}) reduce to 1D integrals, i.e.,

\begin{equation}
    S^{\pm,+}_{\bm \Upsilon',\alpha_0';\bm \Upsilon,\alpha_0} = \frac{2}{\sigma^2}e^{-\frac{\Delta K^2}{4\sigma^2}-\frac{\overline{K}^2}{\sigma^2}}\int dk\, k e^{-\frac{k^2}{\sigma^2}-i\omega_k\Delta\alpha_0}I_0(ky)S^{\pm,+}_{k}\,,
    \label{eq-VII:smatrix-4-wp-iso}%
\end{equation}
    
where $y^2=4\overline{K}^2/\sigma^4 - \Delta B^2 +4i \overline{\bm K}\cdot \Delta \bm B/\sigma^2$ (see App. \ref{app:amplitudes}). In the $\sigma \ll \omega_{\overline K}$ limit, we can perform an expansion similar to the one in Sec. \ref{sec:BIUls}, and find the approximate expressions for the transition probability densities up to $O(\sigma^2|\Delta\alpha_0|/\omega_{\overline K})$ and $O(\sigma^2/\gamma^2)$ corrections (see App. \ref{app:amplitudes}):
\begin{equation}
    |S^{\pm,+}_{\bm \Upsilon', \bm \Upsilon;\Delta\alpha_0}|^2\approx|S^{\pm,+}_{\overline{\bm{K}}}|^2 \exp{-\frac{\Delta K^2}{2\sigma^2}-\frac{\sigma^2}{2}\Delta B^2_\perp - \frac{\sigma^2}{2}D_\parallel^2
    \label{eq-VII:smatrix-iso-approx}%
    }\,,
\end{equation}
where $\bm B_\parallel$ are the components of the anisotropy localization parallel to the mean momentum $\overline{\bm K}$, $\bm B_\perp = \bm B-\bm B_\parallel$ are instead the perpendicular components, $\bm D_\parallel\equiv \Delta \bm B_\parallel - \bm v_{\overline K}(\Delta\alpha_0+\tau_\pm)$, and $\tau_\pm \equiv -\partial_{\omega_k} \arg{S_k^{\pm,+}}|_{\omega_{\overline K}}$ is the analogue of the Wigner time delay \cite{Wigner:1955zz} (for a derivation of the Wigner time delay for a closed FLRW model see \cite{Berkimbayev:2026xgu}). Therefore, in this limit, the wave packet transition amplitudes factorize in the S-matrix elements of Eq. (\ref{eq-V:R-T-abs-complete}), evaluated at the mean momentum $\overline{\bm K}$, times a Gaussian profile that privileges an elastic $\bm K' \simeq \bm K$ and driftless $\bm B_\perp' \simeq \bm B_\perp$ transition along the delayed Kasner trajectory $\bm B'_\parallel \simeq \bm B_\parallel + \bm v_{\overline K}(\Delta \alpha_0 + \tau_\pm)$. Hence, the dependence of the scattering probabilities on the incoming mean momentum ${\overline{\bm K}}$ follows straightforwardly from Sec. \ref{sec:rqtaim}. In particular, the bouncing transition cannot be neglected for $\omega_{\overline K} \lesssim \omega_{th}$, while the collapse transition dominates at sufficiently high values of $\omega_{\overline K}$. Since we are now dealing with localized states, this dependence acquires a more precise meaning. In light of the wave packets' analysis in Sec. \ref{sec:BIUls}, our results show that a bouncing transition is in general very likely for quantum Universe states, i.e., those that quickly delocalize in anisotropy space. High-frequency states would have a non-negligible probability of performing a Bounce in the Dirac delta limit of the semiclassical effective energy density $\tilde{\rho}_\phi$, but it would require a ghost phase of the inflaton field. One could also argue that states with sufficiently large support in momentum space can have a higher probability of performing a Quantum Big Bounce compared to semiclassical states. In fact, for $\sigma \sim |\overline{\bm K}|$, the Bounce transition amplitude always gets the contribution of the low-energy region, even when $\omega_K > \omega_{th}$. However, such states enjoy no probabilistic interpretation of the KG current, and they will not be investigated here. In order to have a qualitative depiction of the trajectories followed by the Universe after interacting with the potential, let us discuss the role of the Wigner time delay $\tau_\pm$. By direct computation, we find that this quantity does not depend on the channel over which it is computed, i.e., it is the same for both bouncing and non-bouncing transitions, and $\tau_+=\tau_-\equiv\tau$. The explicit form of $\tau$ reads as (see App. \ref{app:wigner})
\begin{equation}
    \tau = \frac{1}{\gamma} \Re{2\psi_0(1+\epsilon_{\overline K})-\psi_0(1+\nu +\epsilon_{\overline K})-\psi_0(-\nu + \epsilon_{\overline K})}\,,
    \label{eq-VII:tau}%
\end{equation}
where $\psi_0(z)$ denotes the digamma function. If we consider a collapsing transition, $\tau$ indeed represents the average delay of the outgoing trajectory with respect to the incoming one. In fact, considering that the in and out states propagate along the semiclassical trajectories $\bm \beta_{in}(\alpha)=\bm B - \bm v_{\overline K}(\alpha-\alpha_0)\,,\ \bm \beta_{out}(\alpha)=\bm B' - \bm v_{\overline K}(\alpha-\alpha_0')$, and that the transition probability is maximal when $\bm B' = \bm B + \bm v_{\overline K}(\Delta \alpha_0+\tau)$, the outgoing state trajectory is simply the incoming one delayed by $\tau$, i.e., $\bm \beta_{out}(\alpha)=\bm \beta_{in}(\alpha-\tau)$. Moreover, by making use of the $z \to \infty$ expansion of the digamma function, the Wigner time delay approaches the classical value of Eq. (\ref{eq-III:tau_cl}) (see App. \ref{app:wigner}) when $\omega_{\overline K} \gg \gamma$, i.e., $\tau = \tau^{cl}[ 1+ O(\gamma^2/\omega_K^2)]$ (here we keep $\eta/\omega_K^2$ fixed). If instead we consider a bouncing transition, $\tau$ now provides an estimate of the instant at which the Big Bounce occurs. We recall that in the Feynman interpretation of frequency splitting, the expansion states can start propagating only after the collapsing state has interacted with the potential, expectedly in the time interval when the effective energy density is non-negligible (here $\alpha\simeq 0$). A good estimate, depending on the considered wave packet, can be the value $\alpha_B$ at which the collapse and expansion trajectories cross each other semiclassically. In our case, since $\bm \beta_{in}(\alpha)=\bm B - \bm v_{\overline K}(\alpha-\alpha_0)\,,\ \bm \beta_{out}(\alpha)=\bm B' + \bm v_{\overline K}(\alpha+\alpha_0')$ for a Bounce transition, we find indeed that $\alpha_B=-\tau/2$. In Fig. \ref{fig:5}, we show a representation of both collapse and bounce transitions on the $(\alpha,\beta_\parallel)$ plane based on the wave packet semiclassical trajectories.   

\section{\label{sec:concl} Concluding remarks}

In this work, we have investigated whether a Bianchi I Universe can undergo a Quantum Big Bounce in the Wheeler-DeWitt picture when its matter content produces a transient, symmetric bump in the rescaled energy density $\tilde\rho_\phi(\alpha)$. In the Relativistic Quantum Mechanics formulation of the WDW equation \cite{Giovannetti:2022qje,LoFranco:2024nss,lofranco:2026}, the isotropic Misner variable $\alpha$ has been adopted as the relational clock. This choice is consistent at the classical level, since $p_\alpha^2>0$ along every trajectory: $\alpha$ evolves monotonically, and no classical turning point exists. The bounce discussed here is, therefore, a genuinely quantum transition between the two frequency sectors of the theory, in the spirit of Refs. \cite{LoFranco:2024nss,lofranco:2026}. Our main results can be summarized as follows.
\\

First, a transient bump requires, during the collapse, an ultra-stiff phase ($w>1$), violating the Dominant Energy Condition, followed by a phase with $w<1$, while the NEC prevents $\tilde\rho$ from decreasing faster than $e^{-6\Delta\alpha}$ towards the singularity. When the bump is generated by a self-interacting massless scalar field, the reconstructed potential consists of a negative well followed by a positive barrier, and it vanishes asymptotically only for $\gamma>\gamma_{\min}$. A strong and sharp kick, and in particular its Dirac-delta limit, necessarily requires a NEC-violating phase \cite{Rubakov:2014jja}.
\\

At the quantum level, the WDW equation in the presence of the considered effective density is exactly solvable in terms of Ferrers functions. With Feynman boundary conditions, encoding the two possible directions of internal-time propagation, and imposing a one-particle interpretation of the scattering, i.e., the absence of expanding components near the singularity, the bounce and collapse probabilities follow in closed form, see Eqs. (\ref{eq-V:R-T-abs-complete}). The bounce dominates at low energies, i.e., small incoming $\bm K$ and $\tilde\rho_\infty$. Instead, it is exponentially suppressed at high energies, $|R_\nu|^2\propto e^{-2\pi\omega_k/\gamma}$, as already found for the isotropic Universe \cite{LoFranco:2024nss}. Only in the Dirac-delta limit does the high-energy suppression soften into the power law $|R|^2\simeq\xi^2/\omega_k^2$.
\\

As is customary in Quantum Cosmology, we have introduced an overcomplete family of Gaussian states and shown that, for $\sigma\ll\omega_K$, the KG current can be read as the probability density of the anisotropies conditioned on the clock reading $\alpha$ \cite{Giovannetti:2022qje}. These states follow the classical Kasner line for $|\alpha-\alpha_0|\ll \omega_K/\sigma^2$, and then spread anisotropically, the transverse width growing faster than the longitudinal one by the factor $\omega_K^2/\tilde{\rho}_\infty$. A sharp localization over a long relational time interval requires $|\bm K|\gg\sigma$, i.e., Misner's high occupation number states \cite{misner_qc1,LoFranco:2025myd}.
\\

For localized states, the total bounce and collapse probabilities depend only on the momentum distribution of the incoming state, and not on its initial position in the minisuperspace or on the instant at which the outgoing state is localized. For narrow momentum distributions, the transition probabilities factorize into the single-mode probabilities at the mean momentum times a Gaussian profile, which selects an elastic and driftless transition along a Kasner line shifted by the analogue of the Wigner time delay \cite{Berkimbayev:2026xgu,Wigner:1955zz}. The delay is the same for both channels, and it places the bounce at $\alpha_B=-\tau/2$. At high energies, $\tau$ reproduces the classical displacement of the Kasner line induced by $\rho_\phi$. \\

These results draw a coherent picture. The bounce is efficient only for states whose energy is small compared with the inverse width of the bump. Widening this window requires sharper bumps, which the NEC allows only if they are weak. Since the semiclassical states of Sec. \ref{sec:BIUls} require large anisotropy momenta, a smooth, ghost-free matter sector makes the probability of reversing a quasi-classical Kasner collapse strongly suppressed: in the WDW picture, the Quantum Big Bounce of the Bianchi I model is a feature of genuinely quantum states of the anisotropies. This complements the analysis of Ref. \cite{Giovannetti:2022qje}, where anisotropic wave packets were shown to lose their classical localization towards the singularity, and it parallels the closed isotropic case of Ref. \cite{lofranco:2026}, where the bounce is induced by an ekpyrotic potential. It also marks a clear difference with respect to Loop Quantum Cosmology and polymer approaches \cite{Ashtekar:2006wn,Ashtekar:2009vc,Ashtekar:2011ni,Giovannetti:2021bqh,Moriconi:2017bvs}, where the bounce is a semiclassical feature of states sharply peaked on an effective trajectory, and the anisotropies remain finite across it. In this regard, our work provides a confirmation that WDW theory alone is unlikely to remove the cosmological singularity if we require the Universe to approach the Planck era as a semiclassical state and do not include some exotic matter content. Yet, the enlargement of the WDW description to purely quantum states of the Universe, which are instead likely to perform a Bounce, motivates deeper investigations into the emergence of both the classical and the quantum regimes \cite{KirillovMontani1997,KirillovMontani2002}. \\

Some limitations of the present analysis point to natural developments. First, the effective density $\tilde\rho_\phi(\alpha)$ has been quantized as an external, clock-dependent term. This is representative of scalar field states peaked on a classical trajectory, but the map between $U(\phi)$ and $\tilde\rho_\phi(\alpha)$ depends on the anisotropy momentum, so that a given potential induces a different bump on each mode. Here, by considering states sharply peaked around a central frequency, we can assume the presented model remains representative at the quantum level. A full treatment, in which $\phi$ is a quantum degree of freedom and the WDW equation contains the term $e^{6\alpha}U(\phi)$, would remove this assumption. Second, the same scattering construction can be applied to the Mixmaster model \cite{Misner_mixmaster68,misner_qc1,LoFranco:2025myd}, where the potential walls of the Bianchi IX model compete with the matter-induced bump. Third, it is natural to combine the present scattering picture with the cut-off physics of polymer quantum mechanics \cite{Corichi:2006qf,Corichi:2007tf,Lecian:2013rea,Moriconi:2017bvs,Montani:2018uay,Barca:2021qdn,Montani:2018bxv} and with the gauge-fixed and spin-network formulations of the Bianchi models in Loop Quantum Gravity \cite{Cianfrani:2012gv,Bruno:2023all,Bruno:2023aco,Bruno:2026aaz}. In that context, one can ask whether the discreteness of the volume enhances the bounce probabilities computed here, and how the quantum bounce found in the WDW picture connects with the semiclassical bounce of LQC \cite{lofranco:2026}. 

\acknowledgments{S.L.F. would like to thank the TAsP INFN initiative (Rome 1 section) for support. During the preparation of this manuscript, the authors used the Claude Opus 5.5/5.6 models (Anthropic) for consistency checks, literature research, and assistance with drafting and plotting scripts. The authors reviewed, validated, and critically assessed all AI-assisted outputs and take full responsibility for the content of the manuscript. The scripts used to produce the figures of this work are
publicly available on GitHub \cite{LoFranco:scripts}.}

\appendix

\section{\label{app:classical}Classical dynamics and potential reconstruction}

In this Appendix, we derive the classical results used in Secs. \ref{sec:PFBI} and \ref{sec:eedsisf}, namely the relational trajectory of the anisotropies with the associated delay, the equations reconstructing the scalar field potential, and the bounds on $\gamma$.

\subsection{Anisotropy trajectory and classical delay}
Let us start from Hamilton's equations. For a generic lapse function $N$, the constraint in Eq. (\ref{eq-II:ham-constr}) gives $\dot\alpha=-2N(v_0/\lambda)e^{-3\alpha}p_\alpha$ and $\dot\beta_\pm=2N(v_0/\lambda)e^{-3\alpha}p_\pm$. The lapse cancels out in the ratio of the two, and we are left with the relational equation of motion $d\beta_\pm/d\alpha=-p_\pm/p_\alpha$. Here, $p_\pm$ are constants of motion, while $p_\alpha$ is fixed by the constraint itself. On the collapsing branch, where $p_\alpha>0$, the density in Eq. (\ref{eq-III:rho_sech}) yields $p_\alpha^2=p_{\alpha,\infty}^2+\eta\,\text{sech}^2(\gamma\alpha)$. By recalling that $v_\pm=p_\pm/p_{\alpha,\infty}$, and by multiplying both the numerator and the denominator by $\cosh(\gamma\alpha)$, we find
\begin{equation}
    \frac{d\beta_\pm}{d\alpha}=-v_\pm\frac{\cosh(\gamma\alpha)}{\sqrt{\sinh^2(\gamma\alpha)+1+\eta/p_{\alpha,\infty}^2}}\,.
\end{equation}
The numerator is, up to a factor $\gamma$, the derivative of $\sinh(\gamma\alpha)$. The integration from $\alpha=0$ is therefore immediate, and it returns the inverse hyperbolic sine appearing in the trajectory of Sec. \ref{sec:eedsisf}.

The delay follows from the behavior of this trajectory far from the bump. Since $\sinh^{-1}x\simeq\pm\log(2|x|)$ for $x\to\pm\infty$, we have
\begin{equation}
    \beta_\pm(\alpha)\xrightarrow[\alpha\to\pm\infty]{}\beta_\pm(0)-v_\pm\left[\alpha\mp\frac{1}{2\gamma}\log\left(1+\frac{\eta}{p_{\alpha,\infty}^2}\right)\right],
\end{equation}
where the sign in the square brackets refers to the limit considered, and not to the anisotropy component. Both limits are Kasner lines with the same velocity, as expected from the conservation of $p_\pm$, but they are displaced in opposite directions. If we call $\beta^\kappa_\pm(\alpha)$ the incoming line at $\alpha\to+\infty$, the outgoing one is $\beta_\pm^\kappa(\alpha-\tau^{cl})$, and the sum of the two displacements gives exactly the $\tau^{cl}$ of Eq. (\ref{eq-III:tau_cl}). Its negative sign has a simple meaning. The bump increases $p_\alpha$ and thus reduces $|d\beta_\pm/d\alpha|$, so that the anisotropies evolve more slowly while the Universe crosses it.

\subsection{Reconstruction of the potential}
We now look for the potential $U(\phi)$ that generates a given $\tilde\rho_\phi(\alpha)$. Two ingredients are needed: the value of the potential at each $\alpha$, and the relation between $\alpha$ and $\phi$. For the former, we note that the energy density and pressure of the scalar field differ only in the sign of the potential, so that $\rho_\phi+\mathrm p_\phi=e^{-6\alpha}p_\phi^2/v_0^2$. By rescaling the energy density, and by making use of the continuity equation, we obtain
\begin{equation}
    \tilde\rho_\phi=\frac{6}{\mathcal K}p_\phi^2+\lambda e^{6\alpha}U\,,\qquad
    \partial_\alpha\tilde\rho_\phi=6\tilde\rho_\phi-3(\tilde\rho_\phi+\tilde{\mathrm p}_\phi)=6\tilde\rho_\phi-\frac{36}{\mathcal K}p_\phi^2\,,
    \label{eq-A:rho-and-derivative}
\end{equation}
where we used $\lambda/v_0^2=12/\mathcal K$. Eliminating $p_\phi^2$ between the two expressions leaves $\partial_\alpha\tilde\rho_\phi=6\lambda e^{6\alpha}U$, which is Eq. (\ref{eq-III:reconstruction-I}). If we instead solve the second one for the scalar field momentum, we find $p_\phi^2=\mathcal K(6\tilde\rho_\phi-\partial_\alpha\tilde\rho_\phi)/36$. This makes explicit why a violation of the NEC corresponds to $p_\phi^2<0$. The same relation also shows that the NEC can be written as $\partial_\alpha\log\tilde\rho\leq6$, whose integral between $\alpha_1$ and $\alpha_2$ is the bound on $\Delta\alpha$ given in Sec. \ref{sec:PFBI}.

The relation between $\alpha$ and $\phi$ comes again from Hamilton's equations. The scalar field obeys $\dot\phi=Ne^{-3\alpha}p_\phi/v_0$, and dividing $\dot\alpha$ by it gives $\partial_\phi\alpha=-(\mathcal K/6)\,p_\alpha/p_\phi$. For a collapsing Universe and a backward-propagating field we have $p_\alpha>0$ and $p_\phi<0$, and the right-hand side is positive. Inserting $p_\alpha=\sqrt{k^2+\tilde\rho_\phi}$ and the expression of $p_\phi^2$ just found, we recover Eq. (\ref{eq-III:reconstruction-II}).

\subsection{Bounds on \texorpdfstring{$\gamma$}{gamma}}
The lower bound on $\gamma$ comes from requiring a bounded potential. For the density in Eq. (\ref{eq-III:rho_sech}), we have $\partial_\alpha\tilde\rho_\phi=-2\eta\gamma\,\text{sech}^2(\gamma\alpha)\tanh(\gamma\alpha)$, which decays as $e^{-2\gamma|\alpha|}$ on both sides of the bump. In Eq. (\ref{eq-III:reconstruction-I}), this decay competes with the prefactor $e^{-6\alpha}$. At large positive $\alpha$ both factors vanish, while towards the singularity $U$ behaves as $e^{(2\gamma-6)\alpha}$. The potential is then bounded for $\gamma\geq3$. In the limiting case $\gamma=3$ it approaches a constant, while it vanishes asymptotically for $\gamma>3$.

The upper bound is instead a consequence of the NEC. In terms of $\mathrm s=\text{sech}^2(\gamma\alpha)$, we have $\tanh(\gamma\alpha)=-\sqrt{1-\mathrm s}$ for $\alpha<0$, and the condition $6\tilde\rho_\phi-\partial_\alpha\tilde\rho_\phi\geq0$ becomes $3(\mathrm{r+s})\geq\gamma\,\mathrm s\sqrt{1-\mathrm s}$, i.e., the inequality of Sec. \ref{sec:eedsisf}. As this must hold along the whole trajectory, $\gamma$ cannot exceed the minimum over $\mathrm s$ of the right-hand side of that inequality. By setting its logarithmic derivative to zero, we find
\begin{equation}
    \frac{1}{\mathrm{r+s}}-\frac{1}{\mathrm s}+\frac{1}{2(1-\mathrm s)}=0
    \quad\Longrightarrow\quad
    \mathrm s^2+3\mathrm{rs}-2\mathrm r=0\,,
\end{equation}
whose only positive root is $\mathrm s_{\min}$.

The two asymptotic behaviors of $\gamma_{\max}$ follow from those of $\mathrm s_{\min}$. For $\mathrm r\to\infty$, the root tends to $2/3$. Since we are expanding around a stationary point, the deviation of $\mathrm s_{\min}$ from this value affects $\gamma_{\max}$ only through terms that vanish in the limit, and we can directly set $\mathrm s=2/3$ to obtain $\gamma_{\max}\approx\frac{3\sqrt3}{2}(3\mathrm r+2)$. For $\mathrm r\to0$, the root vanishes as $\mathrm s_{\min}\approx\sqrt{2\mathrm r}-3\mathrm r/2$. Substituting it in $\gamma_{\max}=3(1+\mathrm r/\mathrm s_{\min})(1-\mathrm s_{\min})^{-1/2}$ and keeping terms up to first order in $\mathrm r$, we get $\gamma_{\max}\approx3+3\sqrt{2\mathrm r}+15\mathrm r/4$.

\section{\label{app:kg}Probability density of localized states}

Here we derive the two approximate expressions of $P(\bm\beta|\alpha)$ given in Sec. \ref{sec:BIUls}, for the semiclassical and the quantum regimes. The starting point is the exact double integral over $\bm k$ and $\bm k'$ written there. The idea is to use the fact that, for $\sigma\ll\omega_K$, both momenta are confined to a small region around $\bm K$. It is then convenient to describe them through their average displacement from $\bm K$ and their difference, i.e., the variables $\bm q$ and $\Delta\bm k$ introduced in Sec. \ref{sec:BIUls}, so that $\bm k=\bm K+\bm q+\Delta\bm k/2$ and $\bm k'=\bm K+\bm q-\Delta\bm k/2$. This change of variables has unit Jacobian, and the product of the Gaussian weights separates in the two of them:
\begin{equation}
    P(\bm\beta|\alpha)=\frac{1}{4\pi^3\sigma^2}\int d^2q\,d^2\Delta k\;G_{\omega',\omega}\,e^{-\frac{q^2}{\sigma^2}-\frac{\Delta k^2}{4\sigma^2}+i\Delta\bm k\cdot(\bm\beta-\bm B)+i(\omega_k-\omega_{k'})\Delta\alpha}\,.
    \label{eq-B:P-start}
\end{equation}
Both $\bm q$ and $\Delta\bm k$ are thus at most of order $\sigma$, and this is what controls all of the following approximations.

Let us first consider the KG factor. By squaring its definition, we find $G_{\omega',\omega}^2=1+(\omega_k-\omega_{k'})^2/(4\omega_k\omega_{k'})$. The frequency difference is itself of order $\sigma$, so that $G_{\omega',\omega}=1+O(\sigma^2/\omega_K^2)$, and we can replace this factor with one.

We then turn to the frequency difference in the phase. As $\bm k$ and $\bm k'$ are placed symmetrically around $\bm K+\bm q$, all the even terms in $\Delta\bm k$ cancel in the Taylor expansion of $\omega_k-\omega_{k'}$. The leading contribution is then $\Delta\bm k\cdot\nabla_{\bm k}\omega_k$ evaluated at $\bm K+\bm q$, while the first neglected one is cubic. The gradient of the dispersion relation is $\bm k/\omega_k$, which equals $\bm v_K$ at $\bm k=\bm K$, and its first variation along $\bm q$ is given by the matrix of second derivatives $\hat{\bm J}=(\mathbb I-\bm v_K\bm v_K^T)/\omega_K$. This gives the expansion of Sec. \ref{sec:BIUls}, with an error of order $\sigma^3\Delta\alpha/\omega_K^2$.

\paragraph*{Semiclassical regime.} The term $\bm q^T\hat{\bm J}\Delta\bm k\,\Delta\alpha$ is of order $\sigma^2|\Delta\alpha|/\omega_K$, and it can be neglected as long as $|\Delta\alpha|\ll\omega_K/\sigma^2$. Only the linear term survives in this case. Its effect is to replace $\bm\beta-\bm B$ with $\bm\beta-\bm B+\bm v_K\Delta\alpha=\bm\beta-\bm\beta_{cl}(\alpha)$ in the phase of Eq. (\ref{eq-B:P-start}). The two integrals are now independent Gaussians: the one over $\bm q$ gives $\pi\sigma^2$, and the one over $\Delta\bm k$ gives $4\pi\sigma^2\exp\{-\sigma^2[\bm\beta-\bm\beta_{cl}(\alpha)]^2\}$. Their product reproduces the density of the semiclassical regime, already normalized to one. The packet is rigidly transported along the Kasner trajectory, since at this order all of its components share the same velocity $\bm v_K$.

\paragraph*{Quantum regime.} For larger intervals, the bilinear term must be kept. It accounts for the fact that different components of the packet move with slightly different velocities, which is the origin of the spreading. The integral over $\bm q$ is still Gaussian, and it now gives $\pi\sigma^2\exp(-\sigma^2\Delta\alpha^2|\hat{\bm J}\Delta\bm k|^2/4)$, i.e., an additional suppression of large $\Delta\bm k$. To perform the remaining integral, we decompose $\Delta\bm k$ along the eigendirections of $\hat{\bm J}$. Perpendicular to $\bm v_K$, the eigenvalue is $1/\omega_K$. Along $\bm v_K$, it is $(1-v_K^2)/\omega_K=\tilde\rho_\infty/\omega_K^3$, where we used $\omega_K^2-K^2=\tilde\rho_\infty$. In each direction, the coefficient of the quadratic term changes as
\begin{equation}
    \frac{1}{4\sigma^2}\;\longrightarrow\;\frac{1+4\Sigma_{j}^2}{4\sigma^2}\,,\qquad j=\perp,\parallel\,,
\end{equation}
with $\Sigma_\perp$ and $\Sigma_\parallel$ being the quantities defined in Sec. \ref{sec:BIUls}. The integral over $\Delta\bm k$ then has the same form as before, with $\sigma^2$ replaced by $\sigma^2/(1+4\Sigma_j^2)$ in each direction. This is precisely the density of the quantum regime.

\section{\label{app:amplitudes}Transition amplitudes of localized states}

In this Appendix, we justify the expressions of Sec. \ref{sec:tals}, i.e., the total probabilities, the reduction of the amplitudes to one-dimensional integrals, and their approximate form for small $\sigma$.

\subsection{Total probabilities}
The total probabilities $\mathcal P_B$ and $\mathcal P_C$ are obtained by summing the squared modulus of Eq. (\ref{eq-VII:smatrix-4-wp}) over all the possible outgoing states. The squared modulus contains two momentum integrals, over $\bm k$ and $\bm k'$, and the parameters $\bm\Upsilon'$ of the outgoing state appear only in the product of its two Gaussian weights. The integral over $d\Upsilon'$ of this product is the completeness relation of Sec. \ref{sec:BIUls}, and it gives $\delta^{(2)}(\bm k'-\bm k)$. One of the two momentum integrals is thus removed, and we are left with
\begin{equation}
    \int d\Upsilon'\,|S^{\pm,+}_{\bm\Upsilon',\alpha_0';\bm\Upsilon,\alpha_0}|^2=\int d^2k\,|A_{\bm\Upsilon,\alpha_0,\sigma}(\bm k)|^2\,|S^{\pm,+}_{\bm k}|^2\,,
\end{equation}
which are the expressions of $\mathcal P_C$ and $\mathcal P_B$ for the upper and lower sign, respectively. Their sum is one because of the unitarity relation in Eq. (\ref{eq-V:norm-conservatio-unitarity}) and of the normalization of the Gaussian weights. In addition, $\bm B$ and $\alpha_0$ enter the weights only through a phase, which disappears in $|A_{\bm\Upsilon,\alpha_0,\sigma}|^2$, while $\alpha_0'$ has been removed by the delta function. This proves that the total probabilities do not depend on them. The same argument applies to the distributions of the outgoing $\bm K'$, as the integral over $\bm B'$ alone is sufficient to produce the delta function.

\subsection{Reduction to a one-dimensional integral}
For $\sigma_+=\sigma_-=\sigma$, the two Gaussian weights in Eq. (\ref{eq-VII:smatrix-4-wp}) can be combined by completing the square around the average momentum, $(\bm k-\bm K)^2+(\bm k-\bm K')^2=2(\bm k-\overline{\bm K})^2+\Delta K^2/2$. Their product then reads as
\begin{equation}
    \frac{1}{\pi\sigma^2}\,e^{-\frac{\Delta K^2}{4\sigma^2}-\frac{\overline K^2}{\sigma^2}}\,e^{-\frac{k^2}{\sigma^2}-i\omega_k\Delta\alpha_0+\bm k\cdot\bm w}\,,\qquad
    \bm w\equiv\frac{2\overline{\bm K}}{\sigma^2}+i\Delta\bm B\,.
    \label{eq-C:weights}
\end{equation}
The direction of $\bm k$ appears only in the last term of the exponent, because both $\omega_k$ and $S^{\pm,+}_{\bm k}$ depend on its modulus alone. In polar coordinates, the angular integral of $e^{\bm k\cdot\bm w}$ is the standard representation of the modified Bessel function, and it gives $2\pi I_0(ky)$ with $y^2=\bm w\cdot\bm w$. This is well known for a real vector $\bm w$, and it also holds for the complex one considered here, since both sides are entire functions of the components of $\bm w$. By expanding the square, we find $y^2=4\overline K^2/\sigma^4-\Delta B^2+4i\overline{\bm K}\cdot\Delta\bm B/\sigma^2$, as in Sec. \ref{sec:tals}. The remaining radial integral is Eq. (\ref{eq-VII:smatrix-4-wp-iso}).

\subsection{Small \texorpdfstring{$\sigma$}{sigma} limit}
We now derive Eq. (\ref{eq-VII:smatrix-iso-approx}). The strategy is the same as in Appendix \ref{app:kg}: the weights confine $\bm k$ to a region of size $\sigma$ around $\overline{\bm K}$, and we expand the other factors in the displacement $\bm p\equiv\bm k-\overline{\bm K}$. To this end, we separate the modulus and the phase of the single-mode amplitudes, $S^{\pm,+}_{\bm k}=|S^{\pm,+}_{\bm k}|e^{i\arg S^{\pm,+}_{\bm k}}$. The modulus varies slowly over the packet, and we evaluate it at $\overline{\bm K}$. The phase must instead be expanded to first order, since it shifts the position of the outgoing packet. From the definition of $\tau_\pm$ and from $\nabla_{\bm k}\omega_k=\bm k/\omega_k$, we have
\begin{equation}
    \arg S^{\pm,+}_{\bm k}-\omega_k\Delta\alpha_0\approx\text{const}-(\Delta\alpha_0+\tau_\pm)\,\bm v_{\overline K}\cdot\bm p\,.
\end{equation}
The delay $\tau_\pm$ thus simply adds to $\Delta\alpha_0$. By including the phase $\bm p\cdot\Delta\bm B$ coming from the weights, the total linear phase is $\bm p\cdot\bm D$, with $\bm D\equiv\Delta\bm B-\bm v_{\overline K}(\Delta\alpha_0+\tau_\pm)$. As $\bm v_{\overline K}$ is parallel to $\overline{\bm K}$, the perpendicular part of this vector is just $\Delta\bm B_\perp$, while the parallel one is the $\bm D_\parallel$ of Sec. \ref{sec:tals}. The amplitude is then a Gaussian integral,
\begin{equation}
    |S^{\pm,+}_{\bm\Upsilon',\alpha_0';\bm\Upsilon,\alpha_0}|\approx|S^{\pm,+}_{\overline{\bm K}}|\,e^{-\frac{\Delta K^2}{4\sigma^2}}\left|\int\frac{d^2p}{\pi\sigma^2}\,e^{-\frac{p^2}{\sigma^2}+i\bm p\cdot\bm D}\right|=|S^{\pm,+}_{\overline{\bm K}}|\,e^{-\frac{\Delta K^2}{4\sigma^2}-\frac{\sigma^2}{4}\left(\Delta B_\perp^2+D_\parallel^2\right)}\,,
\end{equation}
and its square is Eq. (\ref{eq-VII:smatrix-iso-approx}).

It remains to justify the size of the neglected terms. The quadratic term in the expansion of $\omega_k\Delta\alpha_0$ is of order $\sigma^2|\Delta\alpha_0|/\omega_{\overline K}$, and it is the same term responsible for the spreading in Appendix \ref{app:kg}. The single-mode amplitudes, on the other hand, depend on the frequency through the ratio $\omega_k/\gamma$, so that each derivative with respect to $\omega_k$ brings a factor $1/\gamma$. Hence, the quadratic term in their phase is of order $\sigma^2/\gamma^2$. The linear variation of the modulus contributes at the same order, as its first-order effect on the Gaussian integral is a pure phase.

\section{\label{app:wigner}Wigner time delay}

In this last Appendix, we derive the explicit form of $\tau$ in Eq. (\ref{eq-VII:tau}), and we show that it reduces to the classical delay at high energies. To simplify the notation, we write $\omega\equiv\omega_{\overline K}$ and $\epsilon\equiv\epsilon_{\overline K}=i\omega/\gamma$.

\subsection{Explicit form}
First, we show that the two channels share the same delay. From Eqs. (\ref{eq-V:R-T-complete}), the ratio of the two amplitudes is $R_\nu/T_\nu=\sin(\pi\nu)/\sin(\pi\epsilon)$. Since $\nu$ is real and $\sin(\pi\epsilon)=i\sinh(\pi\omega/\gamma)$, this ratio is purely imaginary, and its phase does not change with $\omega$. The phases of $R_\nu$ and $T_\nu$ then differ by a constant, which is irrelevant once we take the derivative, and $\tau_+=\tau_-$.

We can therefore compute $\tau$ from $T_\nu$ alone. As $\epsilon$ is imaginary, $\Gamma(1-\epsilon)$ and $\Gamma(1+\nu-\epsilon)$ are the complex conjugates of $\Gamma(1+\epsilon)$ and $\Gamma(1+\nu+\epsilon)$, respectively. Up to a constant, we have
\begin{equation}
    \arg T_\nu=-2\arg\Gamma(1+\epsilon)+2\arg\Gamma(1+\nu+\epsilon)-\arg\sin[\pi(\nu-\epsilon)]\,.
\end{equation}
The derivative of the first two terms follows from the definition of the digamma function, which gives $\partial_\omega\arg\Gamma(a+\epsilon)=\gamma^{-1}\Re{\psi_0(a+\epsilon)}$ for real $a$. The derivative of the last one produces a cotangent, so that
\begin{equation}
    \tau=\frac{1}{\gamma}\Re{2\psi_0(1+\epsilon)-2\psi_0(1+\nu+\epsilon)-\pi\cot[\pi(\nu-\epsilon)]}\,.
\end{equation}
The cotangent can be rewritten through the reflection formula $\pi\cot(\pi z)=\psi_0(1-z)-\psi_0(z)$, with $z=\nu-\epsilon$. We then shift the arguments of the resulting digamma functions by means of $\psi_0(z+1)=\psi_0(z)+1/z$, and we recall that $\psi_0(\nu-\epsilon)$ and $\psi_0(\nu+\epsilon)$ have the same real part. This leads to
\begin{equation}
    -\Re{\pi\cot[\pi(\nu-\epsilon)]}=\Re{\psi_0(1+\nu+\epsilon)-\psi_0(-\nu+\epsilon)-\frac{2\epsilon}{\epsilon^2-\nu^2}}\,.
\end{equation}
The last term is purely imaginary, and it does not contribute. Inserting this result in the previous equation, one of the two $\psi_0(1+\nu+\epsilon)$ cancels out, and we obtain Eq. (\ref{eq-VII:tau}).

\subsection{Classical limit}
We now consider $\omega\gg\gamma$ at fixed $\eta/\omega^2$. This corresponds to a wave function oscillating many times within the width of the bump, for which we expect the classical behavior to be recovered. From the definition of $\nu$, we have $\nu(\nu+1)=\eta/\gamma^2$, so that $\nu$ grows together with $\omega/\gamma$, and the arguments of all the digamma functions in Eq. (\ref{eq-VII:tau}) are large. They also stay away from the negative real axis, as $\nu/|\epsilon|$ remains finite. We can then use the expansion $\psi_0(z)=\log z-1/(2z)+O(z^{-2})$, together with $\psi_0(1+z)=\psi_0(z)+1/z$. For the first term of Eq. (\ref{eq-VII:tau}), the real part of $1/\epsilon$ vanishes, and we simply find $2\log(\omega/\gamma)$. For the other two, we obtain
\begin{equation}
    \Re{\psi_0(1+\nu+\epsilon)+\psi_0(-\nu+\epsilon)}=\log\left(\frac{\omega^2}{\gamma^2}+\nu^2\right)+\frac{\nu}{\omega^2/\gamma^2+\nu^2}+O\!\left(\frac{\gamma^2}{\omega^2}\right).
\end{equation}
The second term on the right-hand side is of order $\gamma/\omega$, and it seems to spoil the estimate given in Sec. \ref{sec:tals}. However, we still have to express $\nu$ in terms of $\eta$. By writing $\nu^2=\eta/\gamma^2-\nu$ and expanding the logarithm, we get a contribution of the same order and opposite sign, and the two cancel each other. We are left with
\begin{equation}
    \gamma\tau=2\log\frac{\omega}{\gamma}-\log\frac{\omega^2+\eta}{\gamma^2}+O\!\left(\frac{\gamma^2}{\omega^2}\right)=-\log\left(1+\frac{\eta}{\omega^2}\right)+O\!\left(\frac{\gamma^2}{\omega^2}\right).
\end{equation}
Since $\omega^2=p_{\alpha,\infty}^2$ for the corresponding classical trajectory, the logarithm is the one in Eq. (\ref{eq-III:tau_cl}), and we recover $\tau=\tau^{cl}[1+O(\gamma^2/\omega^2)]$, as stated in Sec. \ref{sec:tals}.

\bibliographystyle{jsty3-author}
\bibliography{Refs.bib}

\end{document}